\documentclass[%
 aip,
 apl,
 amsmath,amssymb,
 reprint,%
superscriptaddress
]{revtex4-2}

\usepackage{graphicx}% Include figure files
\usepackage{dcolumn}% Align table columns on decimal point
\usepackage{bm}% bold math
\usepackage[utf8]{inputenc}
\usepackage[T1]{fontenc}
\usepackage{mathptmx}
\usepackage{etoolbox}
\usepackage{xcolor}
\usepackage{braket}

\usepackage{siunitx}
\definecolor{aiplink}{RGB}{58,163,219}
\usepackage[colorlinks=true,linkcolor=black,citecolor=black,filecolor=black,urlcolor=aiplink]{hyperref}
\newcommand{\eL}{\varepsilon'_{\rm L}}
\newcommand{\kperp}{{\bf k}_\perp}
\newcommand{\kperpp}{{\bf k}_\perp'}
\newcommand{\sinc}{{\rm sinc}}

\makeatletter
\newcommand*{\aip@formatemail}[1]{%
  \frontmatter@RRAPformat{\produce@RRAP{#1}}%
}
\def\@email#1#2{%
  \endgroup
  \patchcmd{\titleblock@produce}
    {\frontmatter@RRAPformat}
    {\aip@formatemail{*#1\href{mailto:#2}{#2}}\frontmatter@RRAPformat}
    {}{}%
}
\makeatother
\begin{document}

\preprint{AIP/123-QED}

\title{Quantum theory of spontaneous parametric down-conversion in micron-scale periodically poled layered semiconductors}
% Force line breaks with \\
\author{Andrea Alessandrini}
\email{andrea.alessandrini@icfo.eu}
\altaffiliation{Present address: ICFO-Institut de Ci\`encies Fot\`oniques, The Barcelona Institute of Science and Technology, 08860 Castelldefels (Barcelona), Spain}
\affiliation{Department of Physical and Chemical Sciences, University of L'Aquila, Via Vetoio, 67100 L'Aquila, Italy}
\author{Benjamin Braun}
\affiliation{Vienna Center for Quantum Science and Technology, University of Vienna, Faculty of Physics, 1090 Vienna, Austria}
\affiliation{Vienna Doctoral School in Physics, University of Vienna, Faculty of Physics, 1090 Vienna, Austria}
\author{Leone Di Mauro Villari}
\affiliation{Department of Physical and Chemical Sciences, University of L'Aquila, Via Vetoio, 67100 L'Aquila, Italy}
\author{Simone Paganelli}
\affiliation{Department of Physical and Chemical Sciences, University of L'Aquila, Via Vetoio, 67100 L'Aquila, Italy}
\author{Josip Bajo}
\affiliation{Vienna Center for Quantum Science and Technology, University of Vienna, Faculty of Physics, 1090 Vienna, Austria}
\affiliation{Vienna Doctoral School in Physics, University of Vienna, Faculty of Physics, 1090 Vienna, Austria}
\author{Philip Walther}
\affiliation{Vienna Center for Quantum Science and Technology, University of Vienna, Faculty of Physics, 1090 Vienna, Austria}
\affiliation{University of Vienna, Research Platform for Testing the Quantum and Gravity Interface (TURIS), Boltzmanngasse 5, 1090 Vienna, Austria}
\affiliation{Christian Doppler Laboratory for Photonic Quantum Computer, Faculty of Physics, University of Vienna, 1090 Vienna, Austria}
\author{Chiara Trovatello}
\affiliation{Dipartimento di Fisica, Politecnico di Milano, Piazza L. da Vinci 32, I-20133 Milano, Italy}
\author{Lee A. Rozema}
\affiliation{Vienna Center for Quantum Science and Technology, University of Vienna, Faculty of Physics, 1090 Vienna, Austria}
\author{Andrea Marini}
\email{andrea.marini@univaq.it}
\affiliation{Department of Physical and Chemical Sciences, University of L'Aquila, Via Vetoio, 67100 L'Aquila, Italy}
\affiliation{CNR-SPIN, c/o Dip.to di Scienze Fisiche e Chimiche, Via Vetoio, Coppito (L'Aquila) 67100, Italy}

\date{\today}

\begin{abstract}
Non-centrosymmetric van der Waals crystals, such as rhombohedral transition metal dichalcogenides (3R-TMDs), offer a promising platform for nonlinear quantum optics thanks to their strong second-order nonlinearity and crystal symmetry, enabling the generation of polarization-entangled photon pairs via spontaneous parametric down-conversion (SPDC). However, their brightness is limited by the intrinsic coherence length. Periodically-poled stacks of 3R-TMDs overcome this limitation, enabling quasi-phase-matched SPDC in micron-thick structures. Here, we develop a quantum-optical theory of SPDC in finite periodically poled stacks that accounts for multiple reflections of the pump and generated photons, pump absorption, the full nonlinear susceptibility tensor, and realistic collection optics. We derive closed-form two-photon amplitudes for forward, backward, and counter-propagating emission. Applied to 3R-MoS$_2$, our model reveals that optimal poling restores the quadratic scaling of the photon-pair generation rate with the number of slabs, $N$, while Fabry--P\'erot resonances can strongly enhance or suppress emission relative to the conventional $N^2$ quasi-phase-matching scaling within nanometer-scale thickness windows. Remarkably, pump reflections enable quasi-phase-matched backward generation, allowing counter-propagating photon pairs to outnumber forward-emitted pairs. We further show that the emitted polarization state is governed by the pump polarization, yielding maximal entanglement for linearly polarized excitation, while high state purity can be maintained under realistic collection {into a single-mode fiber}. These results establish practical design principles and fabrication tolerances for compact sources of polarization-entangled photons based on periodically-poled van der Waals semiconductors.
\end{abstract}

\maketitle

\section{Introduction}
\label{intro}

Polarization-entangled photon pairs are a key resource for quantum communication, computation and sensing \cite{bennett1993teleporting,zukowski1993event,dowling2003,o2009photonic}, and are routinely produced by the second-order nonlinear optical process known as spontaneous parametric down-conversion (SPDC) in bulk crystals using either birefringent phase matching \cite{kwiat1995new,kwiat1999ultrabright} or quasi-phase matching (QPM) in periodically poled (PP) materials \cite{kim2006phase,konig2005efficient,anwar2021entangled}. However, the ongoing trend toward miniaturization and integration in photonics is driving the development of compact quantum light sources that combine high brightness, a well-defined quantum state and a small footprint\cite{wang2020integrated}. PP thin-film lithium niobate (TFLN) waveguides reach very high brightness by confining light over millimeter lengths under strict QPM \cite{zhao2020high,javid2021ultrabroadband,xue2021ultrabright,saravi2021lithium}, but these sources emit co-polarized pairs, entangled in energy and time \cite{javid2021ultrabroadband,xue2021ultrabright}. Because the waveguides are birefringent, each poling period phase-matches a single polarization configuration, and polarization entanglement requires a second, coherent down-conversion process, provided by interferometers, on-chip polarization rotators or a second poled section \cite{kim2006phase,jiao2025electrically,shi2026integrated}.
Nonlinear metasurfaces and subwavelength films relax phase matching altogether and offer flat geometries and control over the emitted state \cite{okoth2019microscale,santiago2021entangled,santiago2021photon,santiago2022resonant,zhang2022spatially,ma2023polarization,solntsev2021metasurfaces}, but typically at substantially lower pair rates (see Sec. \ref{comparison}). 

Layered van der Waals (vdW) materials have recently emerged as  promising platforms for nonlinear quantum optics thanks to their strong second-order nonlinearity\cite{xia2014two,autere2018nonlinear,dogadov2022parametric,Vermeulen_2023} and crystal symmetry, enabling the direct generation of polarization-entangled photon pairs via single-pass SPDC\cite{weissflog2024,liang2025}. In particular, transition metal dichalcogenides (TMDs) have second-order susceptibilities of $10^2$-$10^3$ pm/V \cite{trovatello2025}, which enable second-harmonic generation and optical parametric amplification down to single layer thicknesses \cite{autere2018optical,trovatello2021optical}, though with conversion efficiencies that remain too low for practical quantum-light sources \cite{marini2018constraints}. Their rhombohedral (3R) polytype preserves the broken inversion symmetry at any thickness \cite{strachan2021,shi2017}, so that the conversion efficiency of second-order parametric nonlinear processes scales quadratically with thickness up to the coherence length $L_{\rm c}=\pi/\Delta k$, where $\Delta k$ is the wavevector mismatch between output and input fields in the nonlinear interaction. Because of the large linear dispersion, in 3R-MoS$_2$, $L_c\sim\SI{500}{nm}$ in the vicinity of the telecom wavelength \cite{zhao2016,xu2022}. 

SPDC from vdW platforms has been observed in different compounds, \textit{i.e.}, NbOCl$_2$ \cite{guo2023}, 3R-MoS$_2$ \cite{weissflog2024}, 3R-WS$_2$ \cite{feng2024} and rhombohedral boron nitride (rBN) \cite{liang2025}. Below $L_{\rm c}$, the phase mismatch $\Delta k$ is negligible \cite{okoth2019microscale,santiago2021entangled}, and the $C_{3v}$ symmetry of 3R-TMDs enables the direct generation of maximally-entangled Bell states simply by using a linearly-polarized input pump beam, \textit{i.e.}, without compensation optics \cite{weissflog2024} - a functionality that requires further engineering in vdW crystals with different symmetry \cite{guo2024}.

Scaling these sources beyond $L_{\rm c}$ requires compensating the phase mismatch. In vdW crystals this can be achieved by mechanically twisting and stacking consecutive slabs, either by controlling thickness and twist angle of each slab in the vertical stacking\cite{hong2023twist} or by stacking slabs of thickness $L_{\rm c}$, each rotated by $\pi$ relative to each other, reversing the in-plane nonlinear tensor and thereby realizing QPM \cite{tang2024,trovatello2025}. QPM up- and down-conversion over micron-scale thicknesses has been demonstrated in PP 3R-MoS$_2$ \cite{trovatello2025,braun2026}, and QPM-SPDC in chiral ferroelectric nematics \cite{kavvcivc2026quasi}. In PP vdW stacks, poling and propagation both occur along the optical axis, where orthogonally polarized photons experience the same refractive index, so that the native entanglement survives thickness and efficiency scaling \cite{braun2026}. In poled ferroelectrics such as PP KTiOPO$_4$ and LiNbO$_3$ (LN), instead, electric-field poling inverts domains whose walls run parallel to the polar axis, so that QPM requires propagation transverse to it \cite{myers1995quasi}, where the two polarizations see different indices, and polarization entanglement requires interferometric or cascaded schemes \cite{kim2006phase,shi2026integrated}.

A quantitative description of these sources is challenging. Existing descriptions are either based on classical plane-wave models of the poled stack \cite{trovatello2025} or quantum models of single slabs \cite{weissflog2024,feng2024,liang2025} and resonant films \cite{sorensen2025}. Micron-scale stacks of high-index slabs act as low-finesse cavities for both pump and pairs, emit forward, backward and counter-propagating pairs \cite{booth2002counter,son2023photon,lu2025counter,kellner2026counter}, and are collected with high numerical aperture (NA), which mixes directions with different polarization states. The asymptotic-field formalism \cite{liscidini2012asymptotic,yang2008spontaneous} provides canonical modes for structures with reflections and has recently been applied to cavities and counter-propagating pair generation in poled media \cite{tassis2026parametric}, while transfer-matrix descriptions of parametric processes in multilayers have also been developed \cite{poveda2026parametric}. A quantum-optical model that predicts both the brightness and the polarization properties of the pairs detected from a poled vdW stack has yet to be established.

Here, we develop a quantum-optical theory of SPDC and apply it to PP 3R-MoS$_2$. We quantize the field on the asymptotic in- and out-modes of the finite stack, include the complete $\hat\chi^{(2)}$ tensor, the absorption and multiple reflections of the pump, and an aplanatic collection objective, and obtain closed-form two-photon amplitudes and an aperture-integrated density matrix after analytical azimuthal integration (see Sec. \ref{model}). We then predict brightness enhancement (see Sec. \ref{brightness}), the generation of co- and counter-propagating pairs (see Sec. \ref{channels}), the direction-resolved and aperture-integrated entanglement (see Secs. \ref{resolved} and \ref{tomography}), and their scaling and tolerances up to ten poling periods (see Sec. \ref{scaling}), and compare them with experiments and with other compact sources (see Sec. \ref{comparison}).

% =====================================================================
\section{Quantum-optical model}
\label{model}

\subsection{Linear and second-order nonlinear response of a periodically poled 3R-TMD stack}
\label{stack}

\begin{figure*}[t]
\centering
\includegraphics[width=\textwidth]{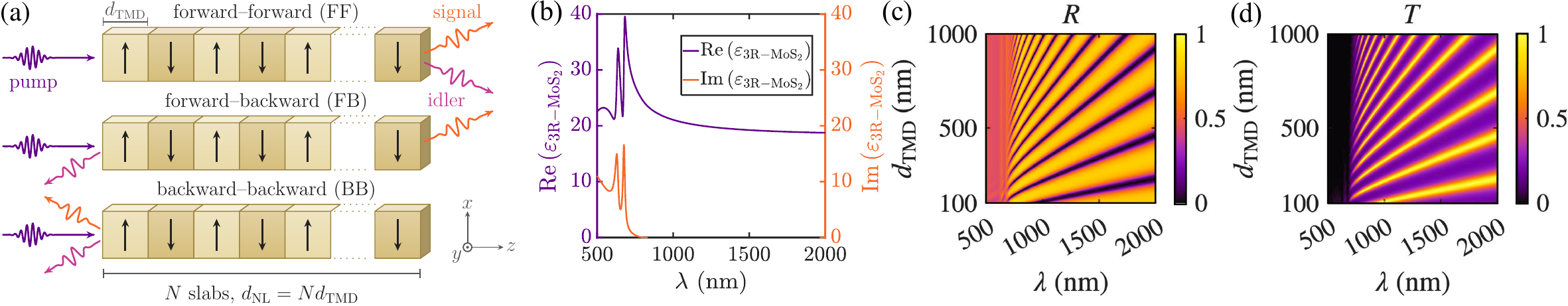}
\caption{(a) Periodically poled stack of $N$ 3R-TMD slabs of thickness $d_{\rm TMD}$, pumped at normal incidence, and the three exit configurations of the pairs, {\it i.e.}, forward-forward (FF), forward-backward (FB) and backward-backward (BB). Arrows mark the armchair axis $x$ of each slab, which the poling rotation reverses, while $z$ is the stacking (optical) axis. (b) Real and imaginary parts of the dielectric function of 3R-MoS$_2$ versus vacuum wavelength $\lambda$ \cite{trovatello2025}. (c) Reflectance $R$ and (d) transmittance $T$ of a single slab versus $\lambda$ and $d_{\rm TMD}$ at normal incidence.}
\label{Fig1}
\end{figure*}

The nonlinear source is a stack of $N$ slabs of thickness $d_{\rm TMD}$ (total thickness $d_{\rm NL}=Nd_{\rm TMD}$) in vacuum, each rotated by $\pi$ about the optical axis $\hat{\bf e}_z$ with respect to the previous one [see Fig. \ref{Fig1}(a)]. A continuous-wave pump of frequency $\omega^{\rm (P)}$ and in-plane polarization $a\hat{\bf e}_x+b\hat{\bf e}_y$, $|a|^2+|b|^2=1$, defined on the armchair ($\hat{\bf e}_x$) and zigzag ($\hat{\bf e}_y$) axes, impinges at normal incidence and generates degenerate pairs at $\omega=\omega^{\rm (P)}/2$. The rotation leaves the uniaxial linear response unchanged, so that, treating it as isotropic (see supplementary material, Sec. \ref{S-isotropy}), the linear problem is that of a homogeneous slab of thickness $d_{\rm NL}$ and dielectric function $\varepsilon_{\rm L}(\omega)$ [see Fig. \ref{Fig1}(b)]. {This approximation is exact for the pump and for the pairs emitted on axis, and it does not affect the polarization state collected in a single rotationally symmetric mode, which is fixed by the crystal symmetry.} We assume a real linear relative dielectric permittivity at the signal frequency $\eL\equiv{\rm Re}\left\{\varepsilon_{\rm L}(\omega)\right\}$, owing to the 3R-MoS$_2$ transparency at the signal wavelength, while keeping the complex index $\tilde n_{\rm L}=\sqrt{\varepsilon_{\rm L}(\omega^{\rm (P)})}$ of the classically treated pump [see Figs. \ref{Fig1}(c,d)], owing to the weak residual absorption at the pump wavelength.

The 3R polytype belongs to point group $C_{3v}$ \cite{shen1984}. With the pump index first, the in-plane elements of the second-order susceptibility that can couple to an in-plane pump are $\chi_{xxx}=-\chi_{xyy}=-\chi_{yxy}=-\chi_{yyx}\equiv\chi_\parallel$ and those with one out-of-plane index are $\chi_{xzx}=\chi_{xxz}=\chi_{yzy}=\chi_{yyz}\equiv\zeta\chi_\parallel$ (see supplementary material, Sec. \ref{S-tensor}). The rotation $C_{2z}:(x,y,z)\to(-x,-y,z)$ reverses only the elements with three in-plane indices, so that in each slab $n$
\begin{equation}
\chi^{(n)}_{ijk}=s_n^{\rm type}\chi_{ijk},\qquad s^{\rm alt}_n=(-1)^{n-1},\quad s^{\rm uni}_n=1,
\label{poling}
\end{equation}
where the alternating sign applies to the in-plane elements and the uniform one to those with a $z$ index. We use $\chi_\parallel=0.1$ nm/V \cite{trovatello2025} and $\zeta=0.4$ \cite{wagoner1998}. For $x$- ($y$-) polarized pump, $\chi_{xxx}=-\chi_{xyy}$ ($\chi_{yxy}=\chi_{yyx}$) opens two coherent pathways with equal amplitudes, which yield the Bell state $\ket{\Phi^-}$ $\left(\ket{\Psi^+}\right)$ \cite{weissflog2024,braun2026}. Since poling reverses all in-plane elements together, QPM can enhance the rate without altering this state.

\subsection{Canonical quantization in the asymptotic-mode basis}
\label{quant}

Following Refs. \onlinecite{liscidini2012asymptotic,yang2008spontaneous,tassis2026parametric}, we quantize the signal/idler fields on the asymptotic modes of the finite stack. For each transverse wavevector $\kperp=k_0\kappa(\cos\beta\hat{\bf e}_x+\sin\beta\hat{\bf e}_y)$, with $k_0=\omega/c$, $\hat{\bf e}_x$ and $\hat{\bf e}_y$ unit vectors along the $x$- and $y$-direction, respectively, and each polarization $\sigma=\{s,p\}$ (TE, TM), the asymptotic-in mode of channel $n=\{{\rm L},{\rm R}\}$ contains a unit incoming wave in the left (L) or right (R) vacuum half-space and outgoing waves in both. The out-modes, with a unit outgoing wave in channel $n$, follow from the in-modes by time reversal, since $\eL$ is real. Both families have exactly canonical operators $\hat a^{\rm in}_{n,\sigma}(\kperp)$ and $\hat b^{\rm out}_{n,\sigma}(\kperp)$ (see supplementary material, Sec. \ref{S-modes}), related by the unitary scattering matrix of the stack.

Inside the stack, each mode is a superposition of a forward ($f=+1$) and a backward ($f=-1$) plane wave with longitudinal wavenumber $K_z=k_0\sqrt{\eL-\kappa^2}$. Summing the multiple reflections at the two faces, the creation operator of an interior plane wave reads
\begin{equation}
\hat a^{{\rm NL}\dagger}_{\kperp,f,\sigma}=\sqrt{\eL} \mathcal A_\sigma\sum_{n={\rm L,R}}\rho_\sigma^{ 1-\delta_{f\xi_n}} \hat b^{{\rm out}\dagger}_{\kperp,n,\sigma},
\label{aNLdag}
\end{equation}
where $\xi_{\rm R}=+1$, $\xi_{\rm L}=-1$,
\begin{equation}
\mathcal A_\sigma=\frac{t_\sigma e^{i(\varphi-\theta)/2}}{1-r_\sigma'^{2}e^{2i\varphi}},\qquad \rho_\sigma=r_\sigma'e^{i\varphi}.
\label{Arho}
\end{equation}
Here, $t_\sigma$ and $r_\sigma'$ are the vacuum-to-medium transmission and medium-to-vacuum reflection Fresnel coefficients, $\varphi=K_zd_{\rm NL}$ and $\theta=k_0\sqrt{1-\kappa^2} d_{\rm NL}$. An interior excitation thus creates a detected photon in the channel in its own propagation direction with weight $\sqrt{\eL}\mathcal A_\sigma$, which includes the Fabry--P\'erot build-up, and in the opposite channel after one more internal reflection, with weight $\sqrt{\eL}\rho_\sigma\mathcal A_\sigma$. The interior operators are therefore not canonical, and their commutators encode the cavity-induced modification of the internal vacuum fluctuations (see supplementary material, Sec. \ref{S-interior}).

\subsection{Derivation of the pair Hamiltonian}
\label{ham}

The pump inside the stack is ${\bf E}^{\rm (P)}(z)=E^{\rm IN}_{\rm VAC}(a\hat{\bf e}_x+b\hat{\bf e}_y)\mathcal E(z)$, where ${\bf E}_{\rm P}=2{\rm Re}\left\{{\bf E}^{\rm (P)}(z)e^{-i\omega^{\rm (P)}t}\right\}$ is the real pump field and $E^{\rm IN}_{\rm VAC}$ the complex amplitude of the pump incident from vacuum, with
\begin{equation}
\mathcal E(z)=E^+e^{i\Phi/2}e^{i\gamma z}+E^-e^{-i\Phi/2}e^{-i\gamma z},
\label{pump}
\end{equation}
$\gamma=k^{\rm (P)}\tilde n_{\rm L}$, $k^{\rm (P)}=\omega^{\rm (P)}/c$, $\Phi=\gamma d_{\rm NL}$ and $z=0$ at the center of the stack. The amplitudes $E^\pm$ of the forward and backward pump waves include multiple reflections and absorption (see supplementary material, Sec. \ref{S-pump}). Keeping the pair-creation terms of the nonlinear interaction Hamiltonian within the undepleted-pump and rotating-wave approximations, and expressing the interior operators through Eq. \eqref{aNLdag} gives
\begin{multline}
\hat{\mathcal H}_{\rm NL}=\hbar \int  d^{2}\kperp  d^{2}\kperpp\sum_{n,n',\sigma,\sigma'}\mathcal G^{(n\sigma),(n'\sigma')}(\kperp,\kperpp)\\
\times\hat b^{{\rm out}\dagger}_{\kperp,n,\sigma}\hat b^{{\rm out}\dagger}_{\kperpp,n',\sigma'}+{\rm h.c.}
\label{HNL}
\end{multline}
For a normally incident pump, the kernel is proportional to $\delta^{(2)}(\kperp+\kperpp)$ and to a sum over the interior directions $f,f'$ of (i) the channel weights of Eq. \eqref{aNLdag}, (ii) the overlaps of the pump-weighted tensor with the unit vectors of the two photons (see supplementary material, Sec. \ref{S-overlaps}), and (iii) the longitudinal structure factors
\begin{multline}
S^{(m)}_{\rm type}=E^+e^{i\Phi/2}D_{\rm type}(\gamma-mK_z)\\
+E^-e^{-i\Phi/2}D_{\rm type}(-\gamma-mK_z),
\label{Sm}
\end{multline}
which depend on $f,f'$ only through $m=f+f'\in\{2,0,-2\}$ (see supplementary material, Sec. \ref{S-polingsums}). Here
\begin{equation}
D_{\rm type}(\Delta)={\rm sinc}\left(\frac{\Delta d_{\rm TMD}}{2}\right)\frac1N\sum_{n=1}^{N}s^{\rm type}_ne^{i\Delta\bar z_n},
\label{Ddef}
\end{equation}
where $\bar z_n=\left(n-\frac{N+1}{2}\right)d_{\rm TMD}$ denotes the center of slab $n$ and ${\rm sinc} x=\sin x/x$. The first term of Eq. \eqref{Sm} describes generation by the forward pump with mismatch
\begin{equation}
\Delta_m=\gamma-mK_z,
\label{Mismatch}
\end{equation}
the second describes generation driven by the pump wave reflected at the exit interface. Furthermore, $m=2$, $0$ and $-2$ correspond to pairs generated forward, counter-propagating and backward inside the stack. The alternating factors $\mathsf A_m\equiv S^{(m)}_{\rm alt}$ multiply the in-plane elements of the second-order susceptibility and are quasi-phase-matched for ${\rm Re}\{\Delta_2\}d_{\rm TMD}=\pi$, while the uniform factors $\mathsf U_m\equiv S^{(m)}_{\rm uni}$ multiply the elements with a $z$ index. 

\subsection{Closed-form expressions of the two-photon amplitudes, detected state and rate}
\label{kernel}

For a given exit configuration $(n,n')$, where ${\rm FF}=({\rm R},{\rm R})$, ${\rm BB}=({\rm L},{\rm L})$ and ${\rm FB}=({\rm R},{\rm L})$, the kernel reduces to a $2\times2$ polarization matrix, $\mathcal G=\mathcal N_0\delta^{(2)}(\kperp+\kperpp)M^{(n,n')}(\kperp)$, whose rows refer to the photon at $\kperp$ and columns to its partner at $-\kperp$, both ordered as $(p,s)$,
\begin{equation}
M^{(n,n')}=\begin{bmatrix}a_{pp}c_{\rm P}+b_{pp}c_{\rm P}^{(z)} & a_{ps}s_{\rm P}+b_{ps}s_{\rm P}^{(z)}\\
a_{sp}s_{\rm P}+b_{sp}s_{\rm P}^{(z)} & a_{ss}c_{\rm P}\end{bmatrix}.
\label{M}
\end{equation}
Here $\mathcal N_0=\omega E^{\rm IN}_{\rm VAC}d_{\rm NL}/(2\eL\mathcal L)$, with $\mathcal L$ a quantization length that drops out of all rates. The pump enters only through $c_{\rm P}=a\cos2\beta-b\sin2\beta$, $s_{\rm P}=a\sin2\beta+b\cos2\beta$, $c_{\rm P}^{(z)}=a\cos\beta+b\sin\beta$ and $s_{\rm P}^{(z)}=a\sin\beta-b\cos\beta$, while the seven amplitudes $a_{\sigma\sigma'}$ (in-plane elements) and $b_{\sigma\sigma'}$ (out-of-plane elements) depend only on $\kappa$ and are listed in Table \ref{summary} (see supplementary material, Sec. \ref{S-amplitudes}).

\begin{table*}[t]
\caption{Closed forms of the seven amplitudes of Eq. \eqref{M} in the three exit configurations, with $\bar K=\sqrt{\eL-\kappa^2}$, $\Lambda=\eL\chi_\parallel$, $P_{ss}=\Lambda\mathcal A_s^2$, $P_{pp}=-\Lambda\mathcal A_p^2\bar K^2/\eL$, $P_{pp}^{(z)}=\Lambda\mathcal A_p^2\zeta\kappa\bar K/\eL$, $P_{\rm mix}=\Lambda\mathcal A_s\mathcal A_p\bar K/\sqrt{\eL}$ and $P_{\rm mix}^{(z)}=\Lambda\mathcal A_s\mathcal A_p\zeta\kappa/\sqrt{\eL}$.}
\label{summary}
\begin{ruledtabular}
\begin{tabular}{cccc}
 & FF $({\rm R},{\rm R})$ & BB $({\rm L},{\rm L})$ & FB $({\rm R},{\rm L})$\\ \hline
$a_{ss}/P_{ss}$ & $\mathsf A_2+2\rho_s\mathsf A_0+\rho_s^2\mathsf A_{-2}$ & $\rho_s^2\mathsf A_2+2\rho_s\mathsf A_0+\mathsf A_{-2}$ & $\rho_s(\mathsf A_2+\mathsf A_{-2})+(1+\rho_s^2)\mathsf A_0$\\
$a_{pp}/P_{pp}$ & $\mathsf A_2-2\rho_p\mathsf A_0+\rho_p^2\mathsf A_{-2}$ & $\rho_p^2\mathsf A_2-2\rho_p\mathsf A_0+\mathsf A_{-2}$ & $\rho_p(\mathsf A_2+\mathsf A_{-2})-(1+\rho_p^2)\mathsf A_0$\\
$b_{pp}/P_{pp}^{(z)}$ & $0$ & $0$ & $2(\rho_p^2-1)\mathsf U_0$\\
$a_{sp}/P_{\rm mix}$ & $\mathsf A_2+(\rho_s-\rho_p)\mathsf A_0-\rho_s\rho_p\mathsf A_{-2}$ & $\rho_s\rho_p\mathsf A_2+(\rho_p-\rho_s)\mathsf A_0-\mathsf A_{-2}$ & $\rho_p\mathsf A_2+(\rho_s\rho_p-1)\mathsf A_0-\rho_s\mathsf A_{-2}$\\
$a_{ps}/P_{\rm mix}$ & $=a_{sp}/P_{\rm mix}$ & $=a_{sp}/P_{\rm mix}$ & $\rho_s\mathsf A_2-(\rho_s\rho_p-1)\mathsf A_0-\rho_p\mathsf A_{-2}$\\
$b_{sp}/P_{\rm mix}^{(z)}$ & $\mathsf U_2+(\rho_s+\rho_p)\mathsf U_0+\rho_s\rho_p\mathsf U_{-2}$ & $\rho_s\rho_p\mathsf U_2+(\rho_s+\rho_p)\mathsf U_0+\mathsf U_{-2}$ & $\rho_p\mathsf U_2+(1+\rho_s\rho_p)\mathsf U_0+\rho_s\mathsf U_{-2}$\\
$b_{ps}/P_{\rm mix}^{(z)}$ & $=-b_{sp}/P_{\rm mix}^{(z)}$ & $=-b_{sp}/P_{\rm mix}^{(z)}$ & $-[\rho_s\mathsf U_2+(1+\rho_s\rho_p)\mathsf U_0+\rho_p\mathsf U_{-2}]$
\end{tabular}
\end{ruledtabular}
\end{table*}

To first order in $\hat{\mathcal H}_{\rm NL}$ and omitting the superscript $(n,n')$, the pair with transverse wavevectors $\kperp$ and $-\kperp$ in the specified channel is described by the pure polarization state $M/\|M\|$, with $\|M\|^2=\sum_{\sigma\sigma'}|M_{\sigma\sigma'}|^2$. Polarization analyzers, however, act on fixed laboratory axes. An ideal aplanatic objective \cite{wolf1959electromagnetic,richards1959electromagnetic,novotny2006principles}, lossless and with equal transmission for $p$ and $s$, carries the $(p,s)$ polarization of each photon onto $(\xi_n\hat{\bm\rho},\hat{\bf s})$, with $\hat{\bm\rho}=\cos\beta\hat{\bf e}_x+\sin\beta\hat{\bf e}_y$ and $\hat{\bf s}=-\sin\beta\hat{\bf e}_x+\cos\beta\hat{\bf e}_y$, so that (see supplementary material, Sec. \ref{S-detection})
\begin{equation}
M^{\rm lab}=- \mathcal U(\beta)\mathcal F_{\xi_n}M\mathcal F_{\xi_{n'}}\mathcal U^{\rm T}(\beta),
\label{labmap}
\end{equation}
where $\mathcal U(\beta)$ is the rotation by $\beta$, $\mathcal F_{+1}=\openone$ and $\mathcal F_{-1}={\rm diag}(-1,1)$. Tracing over the directions within the aperture $\kappa\le{\rm NA}$ and converting the longitudinal box modes into a frequency continuum (see supplementary material, Sec. \ref{S-counting}) gives the polarization density matrix of the pairs detected per unit bandwidth,
\begin{equation}
\hat\varrho^{(n,n')}=\frac{4}{1+\delta_{nn'}}\frac{A_\perp}{(2\pi)^2}\frac{|\mathcal L\mathcal N_0|^{2}}{2\pi c^{2}}\int_{\kappa\le{\rm NA}}\frac{d^{2}\kperp}{1-\kappa^{2}} \mathbf m\mathbf m^{\dagger},
\label{rhoR}
\end{equation}
with $\mathbf m=\left(M^{\rm lab}_{xx},M^{\rm lab}_{xy},M^{\rm lab}_{yx},M^{\rm lab}_{yy}\right)^{\rm T}$, $A_\perp$ the transverse area and $(1-\kappa^2)^{-1}$ the product of the longitudinal densities of states of the two photons. For FB, the weight 4 counts both label orders, {\it i.e.}, all counter-propagating pairs. The azimuthal integral is carried out in closed form (see supplementary material, Secs. \ref{S-counting} and \ref{S-harmonics}), and the trace of Eq. \eqref{rhoR} gives the pair rate per unit angular-frequency bandwidth,
\begin{multline}
\frac{dR^{(n,n')}}{d\omega}=\frac{4}{1+\delta_{nn'}}\frac{A_\perp|\mathcal L\mathcal N_0|^{2}k_0^{2}}{8\pi^2c^{2}}\\
\times\int_0^{\rm NA} \frac{\kappa d\kappa}{1-\kappa^{2}}\sum_{\sigma\sigma'}\bigl(|a_{\sigma\sigma'}|^{2}+|b_{\sigma\sigma'}|^{2}\bigr),
\label{rate}
\end{multline}
which does not depend on the pump polarization. For a pump of power $P$, $A_\perp|E^{\rm IN}_{\rm VAC}|^2=P/(2\varepsilon_0c)$ with the field convention of the supplementary material, Sec. \ref{S-pump}, so that $A_\perp$ drops out. Therefore, the rate depends on the pump power and not on the beam area, exactly for the plane-wave pump assumed here and approximately for a focused pump whose angular spread is small compared with the collection aperture.

On axis, the out-of-plane amplitudes vanish and Table \ref{summary} gives, in all three configurations, the state
\begin{equation}
\ket{B_{\rm P}}=a\ket{\Phi^-}-b\ket{\Psi^+},
\label{BP}
\end{equation}
with $\ket{\Phi^\pm}=(\ket{xx}\pm\ket{yy})/\sqrt2$ and $\ket{\Psi^\pm}=(\ket{xy}\pm\ket{yx})/\sqrt2$. $\ket{B_{\rm P}}$ is maximally entangled for any linear pump and a product state for a circular one. We take it as the target state and characterize the pair emitted along a given direction by its fidelity $F=|\langle B_{\rm P}|\mathbf m\rangle|^2/\|\mathbf m\|^2$, computed in the laboratory frame, its concurrence $C=2|\det M|/\|M\|^2$ \cite{wootters1998entanglement} and the purity $P_{\rm red}=1-C^2/2$ of the single-photon reduced state \cite{rungta2001universal}. For the aperture-integrated state $\hat\rho=\hat\varrho/{\rm tr}\hat\varrho$ we use the fidelity $\langle B_{\rm P}|\hat\rho|B_{\rm P}\rangle$, the purity ${\rm tr}\hat\rho^2$ and the Wootters concurrence \cite{wootters1998entanglement}, 
which can all be evaluated from the azimuthally integrated form of $\hat{\rho}$ (see supplementary material, Secs. \ref{S-harmonics} and \ref{S-fidelity}).

% =====================================================================
\section{Results and discussion}
\label{results}

\begin{figure*}[t]
\centering
\includegraphics[width=\textwidth]{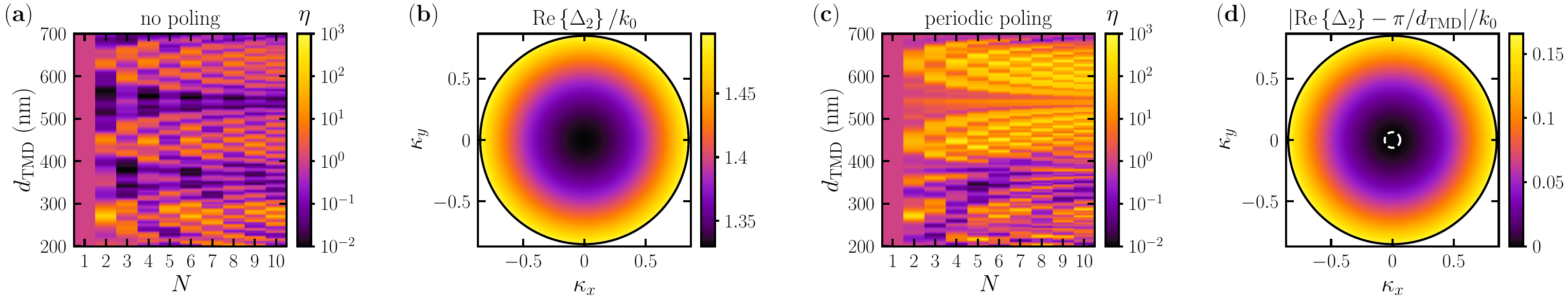}
\caption{(a) Enhancement $\eta_{\rm FF}$ of the forward pair rate, see Eq. \eqref{eta}, versus $N$ and $d_{\rm TMD}$ for a stack without poling, {\it i.e.}, a single crystal of thickness $Nd_{\rm TMD}$. (b) Phase mismatch ${\rm Re} \left\{\Delta_2\right\}/k_0$ of the forward process, see Eq. \eqref{Mismatch}, across the aperture, $\kappa_{x,y}=k_{x,y}/k_0$. (c) Same as (a) for the periodically poled stack, on the same color scale. (d) Residual mismatch $|{\rm Re} \left\{\Delta_2\right\}-\pi/d_{\rm TMD}|/k_0$ for $d_{\rm TMD}=586$ nm. The dashed circle marks the cone of exact QPM. $\lambda^{\rm (P)}=780$ nm, $\lambda^{\rm (S)}=\lambda^{\rm (I)}=1560$ nm, ${\rm NA}=0.85$. The rates include pump absorption and do not depend on the pump polarization.}
\label{Fig2}
\end{figure*}

\begin{figure*}[t]
\centering
\includegraphics[width=\textwidth]{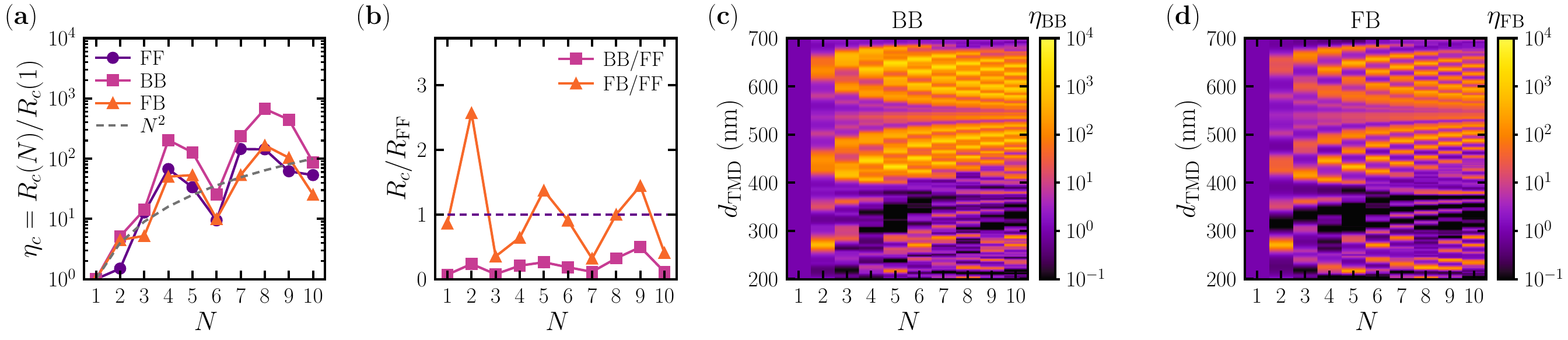}
\caption{(a) Enhancement $\eta_c$, see Eq. \eqref{eta}, of the FF, BB and FB rates versus $N$ for $d_{\rm TMD}=586$ nm. The dashed line is $N^2$. (b) Rates of BB and FB pairs relative to FF pairs. The dashed line marks equal rates. (c,d) $\eta_{\rm BB}$ and $\eta_{\rm FB}$ versus $N$ and $d_{\rm TMD}$ on a common color scale. FB includes all counter-propagating pairs. Other parameters as in Fig. \ref{Fig2}.}
\label{Fig3}
\end{figure*}

We consider 3R-MoS$_2$ stacks pumped at $\lambda^{\rm (P)}=780$ nm, with degenerate pairs at 1560 nm, the dielectric function of Fig. \ref{Fig1}(b) \cite{trovatello2025} and ${\rm NA}=0.85$, as in Ref. \onlinecite{braun2026}. We quantify the effect of stacking through the enhancement
\begin{equation}
\eta_c(N,d_{\rm TMD})=\frac{R_c(N,d_{\rm TMD})}{R_c(1,d_{\rm TMD})},
\label{eta}
\end{equation}
where $R_c$ is the rate of Eq. \eqref{rate} for the exit configuration $c=\{{\rm FF},{\rm BB},{\rm FB}\}$, so that a stack is compared with a single slab of the same thickness, as in the experiments of Refs. \onlinecite{trovatello2025,braun2026}.  

\subsection{Phase matching analysis and brightness enhancement}
\label{brightness}

Without poling [see Fig. \ref{Fig2}(a)], pairs generated in different parts of the crystal interfere destructively once its thickness exceeds $L_{\rm c}=\pi/{\rm Re} \left\{\Delta_2\right\}$, and $\eta_{\rm FF}$ stays below $N^2$ for most configurations with $N\ge2$ in the map. The isolated high-rate regions are associated with Fabry--P\'erot resonances rather than phase matching. Indeed, the mismatch does not vanish anywhere in the aperture, and ${\rm Re} \left\{\Delta_2\right\}$ grows from $1.33k_0$ on axis to $1.50k_0$ at its edge [see Fig. \ref{Fig2}(b)]. Poling compensates it with the wavevector $\pi/d_{\rm TMD}$ of the alternating sign of the in-plane susceptibility. For the dielectric function of Ref. \onlinecite{trovatello2025}, exact QPM occurs on axis at $d_{\rm QPM}\simeq586.4$ nm, and at $d_{\rm TMD}=586$ nm the residual mismatch is at most $0.17k_0$ over the whole aperture [see Fig. \ref{Fig2}(d)], one order of magnitude below ${\rm Re}\left\{\Delta_2\right\}$. Consequently, under suitable poling [see Fig. \ref{Fig2}(c)], the rate grows with $N$, and $\eta_{\rm FF}$ reaches values up to $\approx 6\times10^2$.

The non-monotonic dependence on $N$ and the fringes of Fig. \ref{Fig2}(c) arise from Fabry--P\'erot resonances. The round-trip phases of pump and pairs depend on the total thickness, and a stack may be resonant when a single slab is not (and vice versa). Accordingly, the largest values of $\eta$ are found where the reference slab is far from resonance. The same resonances make the rate sensitive to the slab thickness, as briefly discussed in Sec. \ref{scaling}.

\subsection{Characterization of co- and counter-propagating pairs}
\label{channels}

A single 586-nm slab emits mostly FF and FB pairs, with ${\rm BB}/{\rm FF}=0.07$ and ${\rm FB}/{\rm FF}=0.86$. As $N$ increases, all rates grow [see Fig. \ref{Fig3}(a)], but their ratios oscillate [see Fig. \ref{Fig3}(b)]. The pump reflected at the exit face drives a backward process, through the second term of $\mathsf A_{-2}$ in Eq. \eqref{Sm}, whose mismatch $-\gamma+2K_z=-\Delta_2$ is compensated by the same poling. By Table \ref{summary}, each exit channel is a coherent superposition of pairs generated forward or backward and of counter-propagating pairs redirected by internal reflections. The maps in Figs. \ref{Fig3}(c,d), together with Fig. \ref{Fig3}(b), show configurations of $(N,d_{\rm TMD})$ in which FB pairs outnumber FF pairs. Such counter-propagating pairs, whose photons leave the stack on opposite sides and are thus deterministically separated, require sub-micron poling periods, or higher-order QPM, in conventional QPM crystals \cite{booth2002counter,kellner2026counter}, whereas here they arise from internal reflections.

\subsection{Analysis of direction-resolved entanglement}
\label{resolved}

\begin{figure*}[t]
\centering
\includegraphics[width=\textwidth]{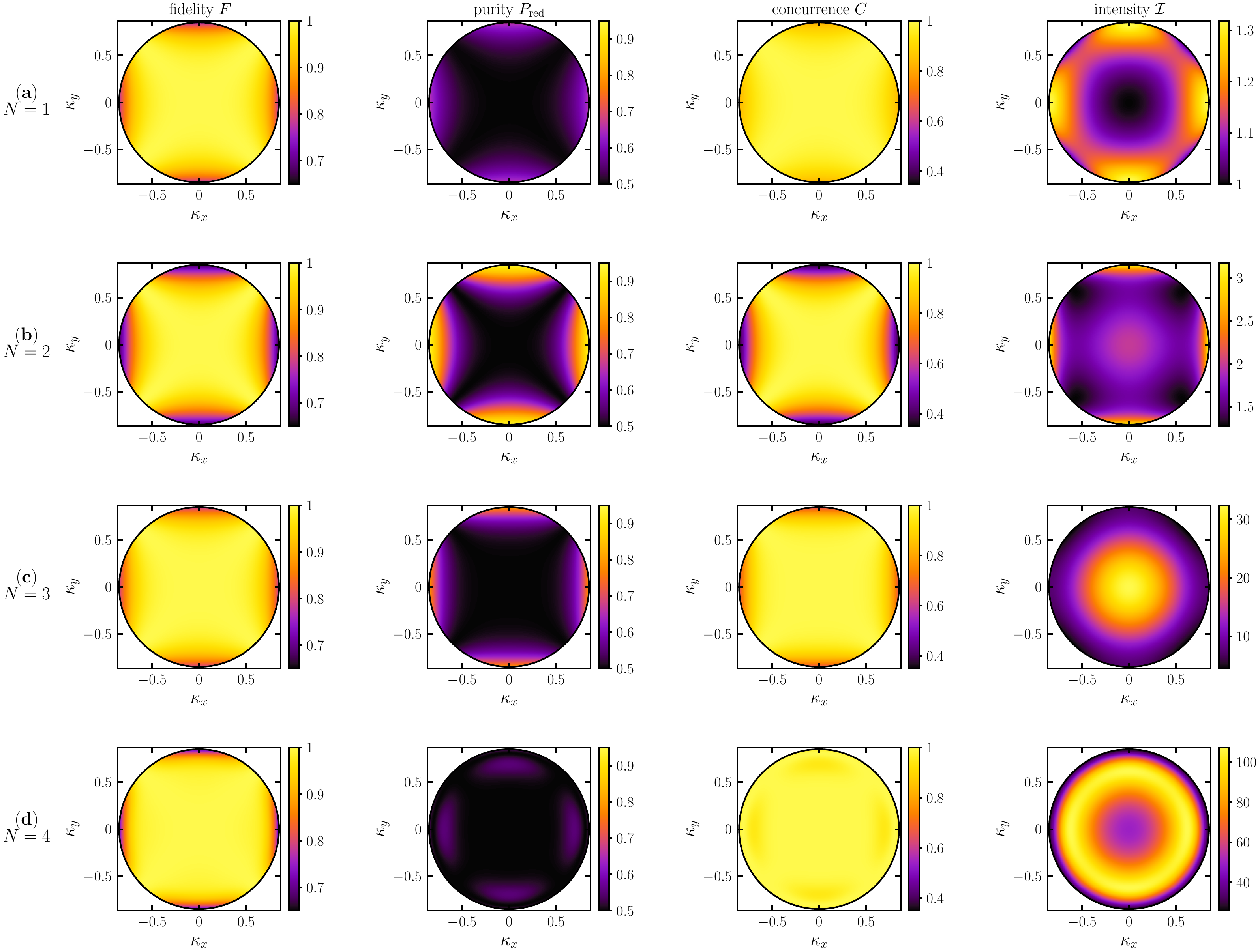}
\caption{Direction-resolved states of FF pairs for (a) $N=1$, (b) 2, (c) 3 and (d) 4 slabs of 586 nm and $x$-polarized pump, versus the transverse wavevector $\kappa_{x,y}=k_{x,y}/k_0$ of one photon, whose partner has transverse wavevector $-\kperp$. From left to right: fidelity $F$ to $\ket{B_{\rm P}}=\ket{\Phi^-}$, Eq. \eqref{BP}, purity $P_{\rm red}=1-C^2/2$ of the single-photon reduced state, concurrence $C$, and angular density $\mathcal I$ of the pair rate, normalized to its on-axis value for $N=1$. The black circle marks ${\rm NA}=0.85$.}
\label{Fig4}
\end{figure*}

Fig. \ref{Fig4} shows the direction-resolved pure polarization state of FF pairs with transverse wavevectors $\kperp$ and $-\kperp$ for $N=1$-4 slabs of 586 nm and an $x$-polarized pump. For each direction we build $M$ from Table \ref{summary}, refer it to the laboratory axes with Eq. \eqref{labmap}, and evaluate $F$, $C$ and $P_{\rm red}$. On axis, all stacks emit $\ket{\Phi^-}$, with $F=C=1$. Off axis, the state departs from $\ket{\Phi^-}$ in four lobes centered symmetrically on the crystal axes. 

A single slab, by contrast, emits across the full aperture, with an angular density that grows towards its edge because of the density of states $(1-\kappa^2)^{-1}$ [see Fig. \ref{Fig4}(a), right]. As $N$ increases, QPM narrows the angular acceptance and concentrates the emission around the axis, where the state is closest to $\ket{B_{\rm P}}$, unless a Fabry--P\'erot resonance of the pairs moves it to a ring at larger angles [see Fig. \ref{Fig4}(d)].

\subsection{Generation of pump-controlled Bell states}
\label{tomography}

\begin{figure*}[t]
\centering
\includegraphics[width=0.92\textwidth]{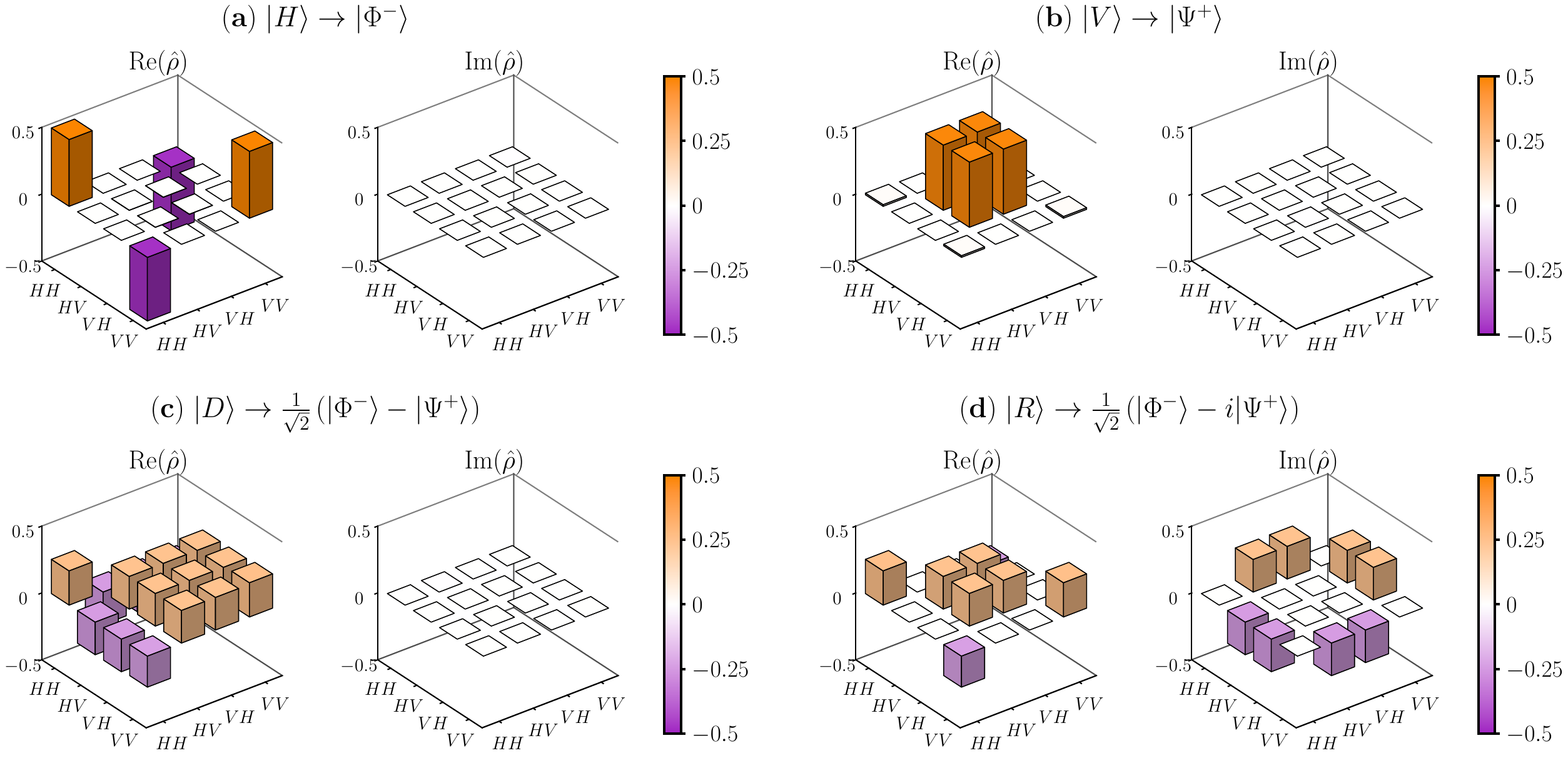}
\caption{Real and imaginary parts of the normalized density matrix $\hat\rho=\hat\varrho/{\rm tr}\hat\varrho$, Eq. \eqref{rhoR}, of FF pairs collected within ${\rm NA}=0.85$ from $N=8$ slabs of 586 nm, in the basis $\ket{HH},\ket{HV},\ket{VH},\ket{VV}$, with $\ket{H}$ along the armchair axis $x$. The pump is polarized along (a) $\ket{H}$, (b) $\ket{V}$, (c) $\ket{D}=(\ket{H}+\ket{V})/\sqrt2$ and (d) $\ket{R}=(\ket{H}+i\ket{V})/\sqrt2$. The titles give the on-axis states of Eq. \eqref{BP}.}
\label{Fig5}
\end{figure*}

Fig. \ref{Fig5} shows the density matrices of FF pairs collected from $N=8$ slabs of 586 nm{, within the isotropic approximation.} On axis, Eq. \eqref{BP} predicts that $\ket{H}$- and $\ket{V}$-polarized pumps yield $\ket{\Phi^-}$ and $\ket{\Psi^+}$, a diagonal pump yields the maximally entangled superposition $(\ket{\Phi^-}-\ket{\Psi^+})/\sqrt2$, and a right-circularly polarized pump yields the separable state $(\ket{\Phi^-}-i\ket{\Psi^+})/\sqrt2=\ket{LL}$ with $\ket{L}=(\ket{H}-i\ket{V})/\sqrt{2}$. The pump polarization thus switches the source between maximally entangled states and a product state without any change of the sample \cite{weissflog2024,braun2026}.

\subsection{Scaling up to ten poling periods}
\label{scaling}

\begin{figure*}[t]
\centering
\includegraphics[width=\textwidth]{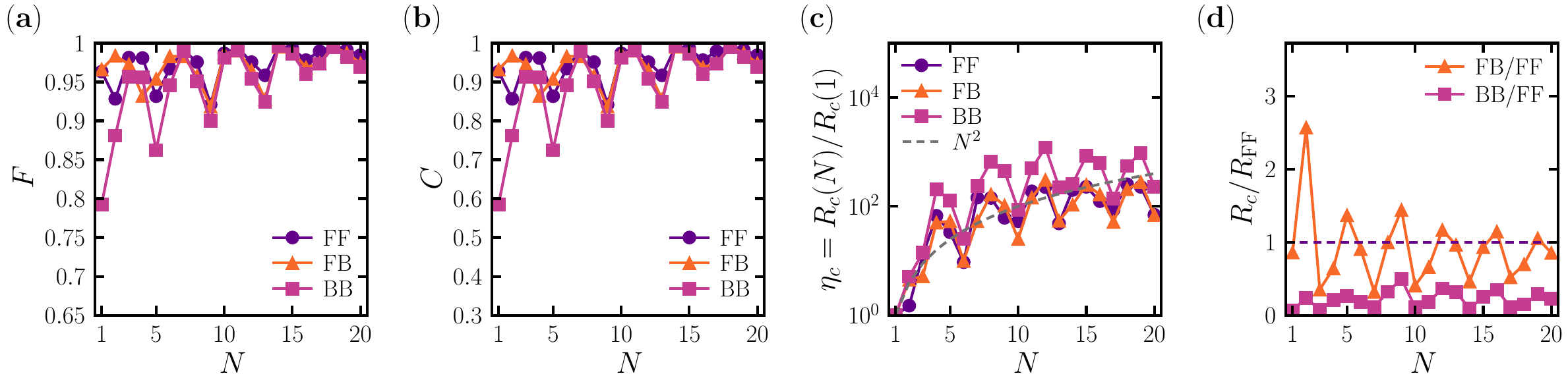}
\caption{Scaling up to $N=20$ slabs, {\it i.e.}, ten poling periods, for $d_{\rm TMD}=586$ nm, an $x$-polarized pump and ${\rm NA}=0.85$. (a) Fidelity to $\ket{\Phi^-}$ and (b) concurrence of the aperture-integrated state of FF, FB and BB pairs. (c) Enhancement $\eta_c$, Eq. \eqref{eta}, with the baseline $N^2$ (dashed). (d) Rates of FB and BB pairs relative to FF pairs. The dashed line marks equal rates. The rates include pump absorption.}
\label{Fig6}
\end{figure*}

Fig. \ref{Fig6} extends the analysis up to $N=20$ slabs of 586 nm. The fidelity and concurrence of the aperture-integrated state oscillate with $N$, following the Fabry--P\'erot resonances of the pairs. {Within the isotropic approximation,} the dips become shallower as $N$ increases, since the angular acceptance of QPM tends to narrow and confine the emission close to the axis. The narrowing angular acceptance and pump absorption reduce the growth of the aperture-integrated rate below the ideal $N^2$ baseline. Pump absorption leads to saturation of the rate envelope beyond $N\approx 12$ [see Fig. \ref{Fig6}(c)]. Absorption also weakens the reflected pump, so that the oscillations of the channel ratios [see Fig. \ref{Fig6}(d)] are also damped. 

Taken together, the maps in Figs. \ref{Fig2}(c) and \ref{Fig3}(c,d) show that variations in slab thickness of only a few nanometers can change the brightness, the dominant exit channel and, since it shifts the resonances of the pairs, also their purity. Since the round-trip phases of pump and pairs accumulate over the whole stack, the Fabry--P\'erot resonances are sharp functions of $d_{\rm TMD}$. Controlling the slab thickness at the nanometer scale, {\it i.e.}, to a fraction of a percent of $d_{\rm TMD}$, is therefore a key requirement for the fabrication of poled stacks.

\subsection{Comparison with other compact sources}
\label{comparison}

\begin{table*}[t]
\caption{\label{compare}Representative compact photon-pair sources compared by
the spectral brightness per squared interaction length, $B/L^2$, in
pairs\,s$^{-1}$\,mW$^{-1}$\,nm$^{-1}$\,mm$^{-2}$. Generated brightness
(gen.) counts pairs within the stated spectral band in the source modes or
collection aperture. Where inferred from measured coincidences, it corrects
for the reported in-band losses. Detected brightness (det.) uses the measured
coincidence rate. Spectral normalization uses the wavelength interval over
which both photons pass the filters, or the emission bandwidth if narrower.
PB denotes pump-selected polarization Bell states, co-pol. denotes
co-polarized pairs, and BIC denotes bound state in the continuum.}
\begin{ruledtabular}
\begin{tabular}{lllllll}
Source & $L$ & $\lambda$ (nm) & Phase matching &
$B/L^2$ (gen.) & $B/L^2$ (det.) & Polarization state\\ \hline\hline
PP-TFLN waveguide \cite{zhao2020high}
  & 5 mm & 1570 & QPM & $2.2\times10^{6}$ & -- & co-pol.\\
PP-TFLN waveguide \cite{javid2021ultrabroadband}
  & 5 mm & 1550 & QPM & $1.5\times10^{6}$ & -- & co-pol.\\
PP-TFLN waveguide \cite{xue2021ultrabright}
  & 6 mm & 1472 & QPM & $4.3\times10^{7}$ & -- & co-pol.\\
PP-TFLN, two sections \cite{shi2026integrated}
  & 8.6 mm & 1550 & QPM (types 0, I) & $1.8\times10^{6}$\footnotemark[1]
  & -- & Bell state, $F=0.993$-$0.998$\\
PP-TFLN microring \cite{ma2020ultrabright}
  & 0.35 mm\footnotemark[2] & 1555 & QPM + cavity
  & $1.5\times10^{12}$ & -- & co-pol.\\
LN film \cite{shinde2026tfln}
  & 8 $\mu$m & 1576 & none & -- & $3.4$ & PB, $F=0.95$-$0.98$\\
LN metasurface \cite{santiago2021photon}
  & 680 nm & 1576 & Mie-like resonances & --
  & $1.7\times10^{4}$\footnotemark[3] & co-pol.\\
LN nonlocal metasurface \cite{zhang2022spatially}
  & 304 nm & 1570 & guided-mode resonances & $1.0\times10^{7}$\footnotemark[3]
  & $7.6\times10^{4}$ & co-pol.\\
GaAs metasurface \cite{santiago2022resonant}
  & 505 nm & 1447 & quasi-BIC resonances & --
  & $\sim8\times10^{3}$ & uncharacterized\\
NbOCl$_2$ \cite{guo2023}
  & 150 nm & 808 & none & $5.4\times10^{8}$ & $1.1\times10^{7}$ & co-pol.\\
3R-MoS$_2$ \cite{weissflog2024}
  & 285 nm & 1576 & none & -- & $5.5\times10^{2}$ & PB, $F=0.84$-$0.96$\\
3R-WS$_2$ \cite{feng2024}
  & 350 nm & 914 & none & $4.3\times10^{7}$ & $4.9\times10^{5}$
  & PB, $F=0.93$-$0.96$\\
rBN \cite{liang2025}
  & 910 nm & 810 & none & $1.2\times10^{8}$ & $1.4\times10^{6}$
  & PB, $F=0.92$-$0.93$\\
PP 3R-MoS$_2$, 2 slabs \cite{tang2024}
  & 1.14 $\mu$m & 1550 & QPM & -- & $4.9\times10^{2}$ & --\\
PP 3R-MoS$_2$, 6 slabs \cite{trovatello2025,braun2026}
  & 3.4 $\mu$m & 1560 & QPM & -- & $2.4\times10^{3}$\footnotemark[4]
  & PB, $F=0.985$-$0.994$\\
PP 3R-MoS$_2$, 8 slabs (this work)\footnotemark[5]
  & 4.7 $\mu$m & 1560 & QPM & $9.1\times10^{6}$ & -- & PB, $F=0.976$\\
\end{tabular}
\end{ruledtabular}
\footnotetext[1]{The brightness sums the type-0 and type-I rates in a
0.3-nm channel and uses the combined poled length. The two fidelity estimates
are inferred from polarization visibilities for two wavelength-channel pairs.}
\footnotetext[2]{$L$ is the ring circumference. The spectral brightness is
normalized to the 16-pm linewidth of a single cavity resonance, obtained
from the loaded quality factor.}
\footnotetext[3]{The Mie metasurface entry uses an approximately 10-nm emission bandwidth
for sample A of Ref. \onlinecite{santiago2021photon}. The nonlocal metasurface entries use an approximately
3-nm emission band, with the generated value based on the reported emission
rate of 2.3-3.5 pairs\,s$^{-1}$\,mW$^{-1}$.}
\footnotetext[4]{The brightness comes from the 12-nm band-pass measurement
in Fig. 5c of Ref. \onlinecite{trovatello2025}. The 1300- and 1500-nm
long-pass measurements give $1.2\times10^{3}$ and $2.6\times10^{3}$ when
normalized by their respective 650- and 125-nm joint passbands. The
fidelities are from Table I of Ref. \onlinecite{braun2026} for linear pumps,
after correction for accidental coincidences and detector imbalance.}
\footnotetext[5]{Model, Eq. \eqref{rate}, for $d_{\rm TMD}=586$ nm,
$\chi_\parallel=0.1$ nm/V, and ${\rm NA}=0.85$. The brightness sums
FF, FB, and BB pairs. The fidelity refers to FF pairs with an $x$-polarized pump{, collected in all spatial modes within this aperture
and computed in the isotropic limit}.}
\end{table*}

Table \ref{compare} places the PP stack among compact pair sources, particularly PP-TFLN waveguides and metasurfaces. The comparison holds at the order-of-magnitude level, since the sources differ in wavelength, collection optics, filters and detectors, and the generated values inferred from coincidence rates depend on the reported detection efficiencies. We compare the sources through $B/L^2$, where the generated spectral brightness $B$ counts the pairs created per second, per mW of pump power and per nm of signal bandwidth in the modes that each source delivers, before coupling and detection losses. For $N=8$ and $d_{\rm TMD}=586$ nm, applying Eq. \eqref{rate} with $\chi_\parallel=0.1$ nm/V and converting to a rate per nm with $|d\omega/d\lambda|=2\pi c/\lambda^2$ at $\lambda=1560$ nm, gives $B/L^2\simeq9\times10^{6}$ pairs\,s$^{-1}$\,mW$^{-1}$\,nm$^{-1}$\,mm$^{-2}$ within ${\rm NA}=0.85$, shared by FF, FB, and BB pairs. For fixed emission modes and negligible pump absorption, ideal QPM gives the reference scaling $B\propto L^2$. In the stack, the angular acceptance, Fabry--P\'erot resonances and pump absorption make $B/L^2$ vary with $N$.

This value falls within the range of PP-TFLN waveguides \cite{zhao2020high,javid2021ultrabroadband,xue2021ultrabright,shi2026integrated} and is comparable to that of an LN nonlocal metasurface \cite{zhang2022spatially}.

The measured six-slab 3R-MoS$_2$ stack gives a detected $B/L^2$ of $2.4\times10^{3}$ with a 12-nm band-pass filter and $2.6\times10^{3}$ with a 1500-nm long-pass filter \cite{trovatello2025}. The band-pass value is about four to five times the values of the two-slab stack \cite{tang2024} and of unpoled 3R-MoS$_2$ \cite{weissflog2024} under their respective measurement conditions. The two six-slab values are about 700-800 times that of an LN film whose C$_{3v}$ symmetry also yields pump-selected Bell states \cite{shinde2026tfln}. What sets the stack apart is thus not $B/L^2$, whose magnitude is similar to values reported for PP-TFLN waveguides and metasurfaces, but the combination of QPM-enhanced brightness with pump-selected Bell states, whose fidelity reaches $0.994$ in the six-slab experiment \cite{braun2026}, a spectral width of hundreds of nanometers \cite{trovatello2025,braun2026} and the predicted generation of counter-propagating pairs, without interferometers or
cascaded poled sections.

% =====================================================================
\section{Conclusions}
\label{concl}

We have developed a quantum-optical model of SPDC in micron-scale periodically poled stacks of 3R-TMDs, based on the canonical quantization of the asymptotic in- and out-modes of the finite stack. It yields closed-form two-photon amplitudes for co- and counter-propagating pairs and, after the collection optics, the rate and the polarization density matrix of the pairs collected within a given numerical aperture, after analytical azimuthal integration. Applied to 3R-MoS$_2$, it shows that poling restores the growth of the pair rate with the number of slabs, while Fabry--P\'erot resonances of pump and pairs modulate the enhancement, which exceeds the QPM baseline $N^2$ for specific combinations of $N$ and slab thickness, within thickness windows of a few nanometers. The pump reflected inside the stack drives a QPM backward process, so that the stack also emits backward and counter-propagating pairs, and the latter can outnumber forward pairs. Poling preserves the native polarization entanglement, since, along the normal to the stack, every stack and exit configuration emits the pump-selected polarization state, which is a Bell state for linear pump polarization, while off-axis emission and the collection aperture {set the fidelity and purity of the state collected in many spatial modes. When both photons are collected in a single-mode fiber, the crystal symmetry selects the same on-axis state, consistent with the fidelities measured in this way in Ref. \onlinecite{braun2026}.} For eight 586-nm slabs and $\chi_\parallel=0.1$ nm/V, the model predicts a spectral brightness per squared interaction length of $9\times10^{6}$ pairs\,s$^{-1}$\,mW$^{-1}$\,nm$^{-1}$\,mm$^{-2}$, within the range of PP-TFLN waveguides and comparable to, or above, that of resonant metasurfaces. The poled stack combines QPM-enhanced brightness with pump-selected Bell states obtainable without interferometers or cascaded poled sections.

These results provide design rules and tolerances for compact entangled-photon sources based on periodically poled layered semiconductors. The slab thickness sets the QPM angle, which should lie inside the collection aperture. The total thickness $Nd_{\rm TMD}$ controls the Fabry--P\'erot phases of the pump and pairs, so $N$ and $d_{\rm TMD}$ should be chosen together to maximize the collected rate. Resonances raise the enhancement above $N^2$ but narrow the thickness window to a few nanometers, so that the slab thickness must be controlled to within this precision.

The longest stacks considered here exceed the six slabs, {\it i.e.}, three poling periods, fabricated so far \cite{trovatello2025,braun2026}. Each additional slab must be transferred with the correct orientation and clean interfaces, and its thickness must match the design within a few nanometers. Our results for $N>6$ should therefore be read as projections that identify promising designs for experimental realization. Pump absorption limits the useful length to about five or six poling periods at 780 nm. Pump photon energies below the absorption edge of the TMD would relax this limit, at the cost of moving the pairs beyond about 2 $\mu$m. The model assumes identical {and free-standing slabs with an isotropic linear response}, a plane-wave pump and evaluation at degenerate signal and idler frequencies. {Including the uniaxial anisotropy of 3R-TMDs is a natural extension of the formalism, since TE and TM modes remain decoupled. It leaves the on-axis and single-mode states unchanged, but is needed to predict quantitatively the purity of pairs collected in many spatial modes at high NA. Predictions for fabricated devices will also require accounting for slab-to-slab thickness and orientation errors and modeling the joint spectrum of the pairs.}

Micron-scale stacks are also compatible with photonic integration. 3R-TMD flakes support waveguiding and grating couplers \cite{xu2022,mooshammer2024}, and a 3R-MoS$_2$ entangled-pair source has recently been assembled between two telecom fiber connectors \cite{laudert2026fiber}. Counter-propagating pairs, which leave the stack on opposite faces, could be coupled to two fibers or waveguides without beam splitters.

\section*{Supplementary Material}
See the supplementary material for the linear and second-order response of the stack, the asymptotic-mode quantization, the pump field, the derivation of the pair Hamiltonian, the polarization overlaps, the structure factors, the closed forms of the amplitudes, the collection optics, photon counting and pair rates, and the closed form of the aperture-integrated density matrix.

\begin{acknowledgments}
The authors thank Prof. Marco Liscidini and Ms. Alessia Stefano for useful discussions. L.D.M.V. acknowledges funding from the Italian Ministry of University and Research, \emph{Young Researchers program} PLASMXUV Grant No. SOE20240000030-CUP E17G24000510001.
S.P. acknowledges support from Istituto Nazionale di Fisica Nucleare (INFN). C.T. acknowledges the European Union’s Horizon Europe research and innovation programme under the Marie Skłodowska-Curie PIONEER HORIZON-MSCA-2021-PF-GF grant agreement No 101066108.
We acknowledge financial support from the Air Force Office of Scientific Research under award numbers FA9550-21-1-0355 (Q-Trust) and FA8655-23-1-7063 (TIQI), as well as the National Foundation for Research, Technology and Development and the Christian Doppler Research Association.
\end{acknowledgments}

\section*{Author Declarations}
\subsection*{Conflict of Interest}
The authors have no conflicts to disclose.

\subsection*{Author Contributions}
{\bf Andrea Alessandrini}: Conceptualization (equal); Methodology (equal); Software; Formal analysis (equal); Investigation (equal); Data curation; Visualization; Writing – original draft; Writing – review \& editing (equal). 
{\bf Benjamin Braun}: Conceptualization (supporting); Methodology (supporting); Formal analysis (supporting); Investigation (equal); Visualization (supporting); Writing – review \& editing (equal). 
{\bf Leone Di Mauro Villari}: Conceptualization (equal); Methodology (equal); Formal analysis (equal); Investigation (equal); Supervision (supporting); Writing – original draft (supporting); Writing – review \& editing (equal). 
{\bf Simone Paganelli}: Methodology (equal); Formal analysis (equal); Investigation (equal); Supervision (supporting); Writing – review \& editing (equal). 
{\bf Josip Bajo}: Methodology (supporting); Visualization (supporting); Writing – review \& editing (equal). 
{\bf Philip Walther}: Methodology (supporting); Investigation (supporting); Writing – review \& editing (equal). 
{\bf Chiara Trovatello}: Conceptualization (supporting); Methodology (supporting); Investigation (equal); Supervision (supporting); Visualization (supporting); Writing – review \& editing (equal). 
{\bf Lee A. Rozema}: Conceptualization (supporting); Methodology (supporting); Investigation (equal); Supervision (supporting); Visualization (supporting); Writing – review \& editing (equal).
{\bf Andrea Marini}: Conceptualization (equal); Methodology (equal); Formal analysis (equal); Investigation (equal); Supervision; Writing – review \& editing (equal). 

\section*{Data Availability Statement}

The data supporting the findings of this study are available in the article and its supplementary material.

% \nocite{*}
\bibliography{aipsamp}% Produces the bibliography via BibTeX.

\clearpage
\onecolumngrid
\setcounter{section}{0}
\setcounter{equation}{0}
\setcounter{table}{0}
\setcounter{figure}{0}
\renewcommand{\theHsection}{supp.\arabic{section}}
\renewcommand{\theHequation}{supp.\arabic{equation}}
\renewcommand{\thesection}{S\arabic{section}}
\renewcommand{\theequation}{S\arabic{equation}}
\renewcommand{\thetable}{S\arabic{table}}
\renewcommand{\thefigure}{S\arabic{figure}}

\begin{center}
{\large\bfseries Supplementary Material for ``Quantum theory of spontaneous parametric down-conversion in micron-scale periodically poled layered semiconductors''\par}
\medskip
Andrea Alessandrini, Benjamin Braun, Leone Di Mauro Villari, Simone Paganelli, Josip Bajo, Philip Walther, Chiara Trovatello, Lee A. Rozema, Andrea Marini
\par\medskip
\today
\end{center}
\section*{Contents}
{\small
\noindent \bfseries \ref{suppTOC0}\quad Linear and second-order response of the poled stack\dotfill\pageref{suppTOC0}\par\normalfont
\noindent \hspace*{1.5em}\ref{suppTOC1}\quad Isotropic linear approximation\dotfill\pageref{suppTOC1}\par\normalfont
\noindent \hspace*{1.5em}\ref{suppTOC2}\quad Second-order susceptibility and ordering of its indices\dotfill\pageref{suppTOC2}\par\normalfont
\noindent \hspace*{1.5em}\ref{suppTOC3}\quad Poling equation\dotfill\pageref{suppTOC3}\par\normalfont
\noindent \bfseries \ref{suppTOC4}\quad Field quantization and asymptotic modes\dotfill\pageref{suppTOC4}\par\normalfont
\noindent \hspace*{1.5em}\ref{suppTOC5}\quad TE/TM basis and canonical modes for an infinite homogeneous isotropic space\dotfill\pageref{suppTOC5}\par\normalfont
\noindent \hspace*{1.5em}\ref{suppTOC6}\quad Asymptotic in-/out-modes as canonical basis of the finite stack\dotfill\pageref{suppTOC6}\par\normalfont
\noindent \hspace*{1.5em}\ref{suppTOC7}\quad Operators for the interior field\dotfill\pageref{suppTOC7}\par\normalfont
\noindent \bfseries \ref{suppTOC8}\quad Boundary conditions applied to the pump field\dotfill\pageref{suppTOC8}\par\normalfont
\noindent \bfseries \ref{suppTOC9}\quad Derivation of the pair Hamiltonian\dotfill\pageref{suppTOC9}\par\normalfont
\noindent \hspace*{1.5em}\ref{suppTOC10}\quad Difference-frequency terms and rotating-wave approximation\dotfill\pageref{suppTOC10}\par\normalfont
\noindent \hspace*{1.5em}\ref{suppTOC11}\quad Coupling Hamiltonian inside the nonlinear stack\dotfill\pageref{suppTOC11}\par\normalfont
\noindent \hspace*{1.5em}\ref{suppTOC12}\quad Basis change to the out-operators\dotfill\pageref{suppTOC12}\par\normalfont
\noindent \bfseries \ref{suppTOC13}\quad Derivation of the polarization overlaps\dotfill\pageref{suppTOC13}\par\normalfont
\noindent \bfseries \ref{suppTOC14}\quad Derivation of longitudinal structure factors and poling sums\dotfill\pageref{suppTOC14}\par\normalfont
\noindent \bfseries \ref{suppTOC15}\quad Closed-form expressions of the amplitudes of the main text\dotfill\pageref{suppTOC15}\par\normalfont
\noindent \hspace*{1.5em}\ref{suppTOC16}\quad Derivation of Table \ref{summary}\dotfill\pageref{suppTOC16}\par\normalfont
\noindent \hspace*{1.5em}\ref{suppTOC17}\quad On-axis limit\dotfill\pageref{suppTOC17}\par\normalfont
\noindent \bfseries \ref{suppTOC18}\quad Modeling of the collection optics\dotfill\pageref{suppTOC18}\par\normalfont
\noindent \bfseries \ref{suppTOC19}\quad Derivation of the expression for the rates\dotfill\pageref{suppTOC19}\par\normalfont
\noindent \hspace*{1.5em}\ref{suppTOC20}\quad Mean photon number\dotfill\pageref{suppTOC20}\par\normalfont
\noindent \hspace*{1.5em}\ref{suppTOC21}\quad Definition of the density matrix\dotfill\pageref{suppTOC21}\par\normalfont
\noindent \hspace*{1.5em}\ref{suppTOC22}\quad Definition of the rates per unit bandwidth\dotfill\pageref{suppTOC22}\par\normalfont
\noindent \bfseries \ref{suppTOC23}\quad Derivation of entanglement measures\dotfill\pageref{suppTOC23}\par\normalfont
\noindent \hspace*{1.5em}\ref{suppTOC24}\quad Bell decomposition of the laboratory kernel\dotfill\pageref{suppTOC24}\par\normalfont
\noindent \hspace*{1.5em}\ref{suppTOC25}\quad Different $\beta$-orders and closed form of the density matrix\dotfill\pageref{suppTOC25}\par\normalfont
\noindent \hspace*{1.5em}\ref{suppTOC26}\quad Derivation of the fidelity\dotfill\pageref{suppTOC26}\par\normalfont
}
\bigskip

\noindent This supplementary material contains the derivations behind Sec. \ref{model} of the main text. 

% =====================================================================
\section{Linear and second-order response of the poled stack}\label{suppTOC0}
\label{S-tensor}

This section details the linear and second-order response of the stack introduced in Sec. \ref{stack} of the main text. We assess the isotropic approximation of the uniaxial linear response, which reduces the linear problem to that of a homogeneous slab of thickness $d_{\rm NL}$, give the $C_{3v}$ second-order susceptibility tensor with the pump index first, and derive the susceptibility of each slab of the poled stack, Eq. \eqref{poling}.

\subsection{Isotropic linear approximation}\label{suppTOC1}
\label{S-isotropy}

The linear dielectric tensor of a 3R-TMD is uniaxial, $\hat\varepsilon={\rm diag}(\varepsilon_{\rm O},\varepsilon_{\rm O},\varepsilon_{\rm E})$, considering the optical axis along $\hat{\bf e}_z$. The plane of incidence remains a symmetry plane, so that TE (ordinary) and TM (extraordinary) waves remain decoupled. Their longitudinal wavenumbers, however, differ,
\begin{equation}
K_{z,s}=k_0\sqrt{\varepsilon_{\rm O}-\kappa^2},\qquad
K_{z,p}=k_0\sqrt{\varepsilon_{\rm O}-\frac{\varepsilon_{\rm O}}{\varepsilon_{\rm E}}\kappa^2},
\label{S-uniaxial}
\end{equation}
where the second expression follows from the extraordinary dispersion relation $k_\perp^2/\varepsilon_{\rm E}+K_{z,p}^2/\varepsilon_{\rm O}=k_0^2$. Both reduce to $\sqrt{\varepsilon_{\rm O}}k_0$ on axis, where the isotropic treatment is exact. In the main text we set $\varepsilon_{\rm L}=\varepsilon_{\rm O}$, {\it i.e.}, the permittivity of Fig. \ref{Fig1}(b) of the main text, $\varepsilon_{\rm O}\approx 19.1$ at $\lambda = 1560$ nm. {This approximation leaves two results exact. First, the pump and the pairs emitted on axis experience only $\varepsilon_{\rm O}$, so that the pump field, the on-axis quasi-phase-matching condition and the on-axis state $\ket{B_{\rm P}}$, Eq. \eqref{BP} of the main text, do not depend on $\varepsilon_{\rm E}$. Second, neither does the state collected in a single spatial mode that is rotationally symmetric about $\hat{\bf e}_z$, such as that of a centered single-mode fiber \cite{braun2026}. Projecting both photons onto this mode averages $\mathbf m$ over the azimuth $\beta$ and leaves only the term $\mathbf c_0$ of Eq. \eqref{S-harmvec}, which is proportional to $\ket{B_{\rm P}}$ for any values of the amplitudes $a_{\sigma\sigma'}$ and $b_{\sigma\sigma'}$.  The anisotropy matters for off-axis pairs collected in many spatial modes. For $\varepsilon_{\rm E}\approx9.6$ \cite{xu2022} ($\varepsilon_{\rm O}/\varepsilon_{\rm E}\approx 2.0$), $K_{z,s}$ and $K_{z,p}$ differ by at most $\approx1.9\%$ of $\sqrt{\varepsilon_{\rm O}}k_0$ for $\kappa\le0.85$, but the phase $(K_{z,s}-K_{z,p})d_{\rm NL}$ accumulates with the number of slabs. The anisotropy then can change the total rate of the stacks of Fig. \ref{Fig6} and can reduce the purity of the state integrated over a large aperture. The off-axis and aperture-integrated fidelities, purities and concurrences of the main text therefore describe the isotropic limit. The uniaxial case follows from the same derivation, since TE and TM waves remain decoupled, and we leave it to future work.} 

\subsection{Second-order susceptibility and ordering of its indices}\label{suppTOC2}

The 3R polytype belongs to the point group $C_{3v}$ ($3m$) \cite{shen1984}. With the armchair axis along $\hat{\bf e}_x$, the $\hat\chi^{(2)}$ tensor of one slab has the in-plane elements $\chi_{xxx}=-\chi_{xyy}=-\chi_{yxy}=-\chi_{yyx}\equiv\chi_\parallel$ and the out-of-plane elements $\chi_{xzx}=\chi_{xxz}=\chi_{yzy}=\chi_{yyz}\equiv\zeta\chi_\parallel$, where the equalities within each set follow from the point group and from the intrinsic permutation symmetry of the two degenerate photons. Elements with a $z$ pump index do not contribute at normal incidence. The first index refers to the pump and the last two to signal and idler. This ordering follows from full permutation symmetry \cite{boyd2003}. Indeed, the polarization radiated at $\omega^{\rm (S)}$ by the pump and the idler is governed by $\chi_{ijk}(\omega^{\rm (S)};\omega^{\rm (P)},-\omega^{\rm (I)})$, whose first index refers to the signal, and for a real susceptibility (transparent, nonresonant medium with negligible absorption at the pump, signal, and idler frequencies, so that the weak pump absorption at 780 nm is kept only in the propagation of the pump)
\begin{equation}
\chi_{ijk}(\omega^{\rm (S)};\omega^{\rm (P)},-\omega^{\rm (I)})=\chi_{jik}(\omega^{\rm (P)};\omega^{\rm (S)},\omega^{\rm (I)}),
\label{S-fullperm}
\end{equation}
which is the susceptibility of the reverse sum-frequency process, whose first index refers to the pump.

\subsection{Poling equation}\label{suppTOC3}

The rotation $C_{2z}$ by $\pi$ about $\hat{\bf e}_z$ is represented by $\mathsf R={\rm diag}(-1,-1,1)$, and the tensor of the rotated slab is
\begin{equation}
\chi'_{ijk}=\mathsf R_{ii'}\mathsf R_{jj'}\mathsf R_{kk'}\chi_{i'j'k'}=(-1)^{n_{\rm in}(ijk)}\chi_{ijk},
\end{equation}
with $n_{\rm in}$ the number of in-plane indices. The all-in-plane elements ($n_{\rm in}=3$) change sign, while those with one $z$ index ($n_{\rm in}=2$) are unchanged. Applying the rotation $n-1$ times gives Eq. \eqref{poling} of the main text. The nonlinear polarization of the stack therefore is
\begin{equation}
\hat P^{(2)}_i({\bf r},t)=\varepsilon_0\sum_{n=1}^{N}w_n(z)\,\chi^{(n)}_{ijk}\hat E_{{\rm TOT},j}\hat E_{{\rm TOT},k},
\label{S-NLPol}
\end{equation}
where $\hat{\bf E}_{\rm TOT}={\bf E}_{\rm P}+\hat{\bf E}$ is the sum of the classical pump and of the quantized signal/idler field, repeated indices are summed, $w_n(z)=\Theta(z-z_{n-1})-\Theta(z-z_n)$ selects slab $n$, and $z_n=-d_{\rm NL}/2+nd_{\rm TMD}$.

% =====================================================================
\section{Field quantization and asymptotic modes}\label{suppTOC4}
\label{S-modes}

This section develops the quantization scheme of Sec. \ref{quant} of the main text. We introduce the TE/TM basis and the Fresnel coefficients, construct the asymptotic in- and out-modes of the finite stack and their canonical operators, and express the interior plane-wave operators through the out-operators, which yields Eqs. \eqref{aNLdag} and \eqref{Arho} and shows that the interior operators are not canonical.

\subsection{TE/TM basis and canonical modes for an infinite homogeneous isotropic space}\label{suppTOC5}

For every $\kperp=k_x\hat{\bf e}_x+k_y\hat{\bf e}_y\neq0$ we introduce the TE unit vector and, for each propagation direction $f=\pm1$, the TM unit vector of a medium of dielectric constant $\varepsilon$,
\begin{equation}
\begin{aligned}
\hat{\mathbf s}(\kperp)&=\frac{\hat{\bf e}_{z}\times\kperp}{k_\perp}=\frac{-k_y\hat{\bf e}_x+k_x\hat{\bf e}_y}{k_\perp},\\
\hat{\mathbf p}^{(f)}&=\hat{\mathbf s}\times\hat{\mathbf k}^{(f)}=\frac{fk_z\hat{\bm\kappa}_\perp-k_\perp\hat{\bf e}_{z}}{\sqrt{\varepsilon}k_0},\\
\hat{\mathbf k}^{(f)}&=\frac{\kperp+fk_z\hat{\bf e}_z}{\sqrt{\varepsilon}k_0},
\end{aligned}
\label{S-TETM}
\end{equation}
where $k_z=\sqrt{\varepsilon k_0^{2}-k_\perp^{2}}$, $k_0=\omega/c$ and $\hat{\bm\kappa}_\perp=\kperp/k_\perp$. The signal/idler field is monochromatic and degenerate at $\omega=\omega^{\rm (P)}/2$, and we introduce a quantization length $\mathcal L$ along $z$, sent to infinity at the end. The mode functions
\begin{equation}
\mathbf u_{\kperp,f,\sigma}(\mathbf r)=\frac{\hat{\mathbf e}^{(f)}_{\sigma} e^{i(\kperp\cdot\mathbf r_\perp+fk_zz)}}{2\pi\sqrt{\varepsilon\mathcal L}},\qquad\sigma=\{s,p\},
\label{S-modefun}
\end{equation}
are normalized with respect to $(\mathbf u,\mathbf v)=\int d^{2}\mathbf r_\perp\int_{-\mathcal L/2}^{\mathcal L/2}dz\,\varepsilon\,\mathbf u^{*}\cdot\mathbf v$. The transverse integral gives $(2\pi)^2\delta^{(2)}(\kperp-\kperpp)$, and the longitudinal one equals $\mathcal L$ for $f'=f$ and $\mathcal L\,\sinc(k_z\mathcal L)$ for $f'=-f$. Since $\hat{\mathbf s}\cdot\hat{\mathbf p}^{(\pm f)}=0$,
\begin{equation}
\begin{aligned}
(\mathbf u_{\kperp,f,\sigma},\mathbf u_{\kperpp,f',\sigma'})={}&\delta^{2}(\kperp-\kperpp)\delta_{\sigma\sigma'}\Bigl[\delta_{ff'}+(1-\delta_{ff'})\hat{\mathbf e}^{(f)}_{\sigma}\cdot\hat{\mathbf e}^{(-f)}_{\sigma}\sinc(k_z\mathcal L)\Bigr]\xrightarrow[\mathcal L\to\infty]{}{}\delta^{2}(\kperp-\kperpp)\delta_{\sigma\sigma'}\delta_{ff'}.
\end{aligned}
\label{S-orthonormal}
\end{equation}
The field operator is \cite{drummond2014,mandelwolf}
\begin{equation}
\hat{\mathbf E}^{(+)}(\mathbf r,t)=i\int d^{2}\kperp\sum_{f,\sigma}\sqrt{\frac{\hbar\omega}{2\varepsilon_0}}\,\hat a_{\kperp,f,\sigma}\mathbf u_{\kperp,f,\sigma}(\mathbf r)e^{-i\omega t},
\label{S-Eop}
\end{equation}
with $[\hat a_{\kperp,f,\sigma},\hat a^{\dagger}_{\kperpp,f',\sigma'}]=\delta^{2}(\kperp-\kperpp)\delta_{ff'}\delta_{\sigma\sigma'}$. The prefactor follows from the field energy. Indeed, for monochromatic propagating fields in lossless nondispersive media the cycle-averaged electric and magnetic energies are equal, and by Eq. \eqref{S-orthonormal}
\begin{equation}
\begin{aligned}
\hat{\mathcal H}_{\rm L}&=\varepsilon_0\int d^3\mathbf r\,\varepsilon\left[\hat{\mathbf E}^{(-)}\cdot\hat{\mathbf E}^{(+)}+\hat{\mathbf E}^{(+)}\cdot\hat{\mathbf E}^{(-)}\right]=\frac{\hbar\omega}{2}\int d^2\kperp\sum_{f,\sigma}\bigl(\hat a^\dagger_{\kperp,f,\sigma}\hat a_{\kperp,f,\sigma}+\hat a_{\kperp,f,\sigma}\hat a^\dagger_{\kperp,f,\sigma}\bigr),
\end{aligned}
\label{S-HF}
\end{equation}
the Hamiltonian of independent oscillators of frequency $\omega$.

The basis \eqref{S-TETM} diagonalizes the linear scattering problem of a planar stack at fixed $(\omega,\kperp)$. The plane of incidence is a mirror plane of the whole problem, and $s$ and $p$ fields have opposite parity under the corresponding reflection, so that the $4\times4$ transfer matrix is block diagonal. For the vacuum/slab interfaces ($\varepsilon=\eL$) and the amplitudes along the unit vectors of Eq. \eqref{S-TETM}, the Fresnel coefficients are \cite{novotny2006principles}
\begin{equation}
\begin{aligned}
t_s&=\frac{2q_z}{q_z+K_z}, & t_s'&=\frac{2K_z}{q_z+K_z}, & r_s'&=\frac{K_z-q_z}{K_z+q_z},\\
t_p&=\frac{2\sqrt{\eL}q_z}{\eL q_z+K_z}, & t_p'&=\frac{2\sqrt{\eL}K_z}{\eL q_z+K_z}, & r_p'&=\frac{K_z-\eL q_z}{K_z+\eL q_z},
\end{aligned}
\label{S-fresnel}
\end{equation}
where the prime denotes the medium-to-vacuum coefficients, $q_z=\sqrt{k_0^{2}-k_\perp^{2}}$ and $K_z=\sqrt{\eL k_0^{2}-k_\perp^{2}}$. They satisfy $r_\sigma=-r'_\sigma$ and $t_\sigma t'_\sigma=1-r'^2_\sigma$.

\subsection{Asymptotic in-/out-modes as canonical basis of the finite stack}\label{suppTOC6}

The asymptotic-in mode of channel $n=\{{\rm L},{\rm R}\}$ is the stationary solution of Maxwell's equations with a unit incoming wave in channel $n$ and outgoing waves in both channels \cite{liscidini2012asymptotic,yang2008spontaneous,tassis2026parametric}. With amplitudes referenced to the center of the stack, the left-incident in-mode reads
\begin{equation}
\begin{aligned}
&\mathbf E^{\rm asy\text{-}in}_{{\rm L},\sigma}(\kperp;\mathbf r)=e^{i\kperp\cdot\mathbf r_\perp}\begin{cases}
\hat{\mathbf e}^{(+1,{\rm v})}_{\sigma}e^{iq_zz}+R_\sigma\hat{\mathbf e}^{(-1,{\rm v})}_{\sigma}e^{-iq_zz}, & z<-d_{\rm NL}/2,\\
A_+\hat{\mathbf e}^{(+1,{\rm m})}_{\sigma}e^{iK_zz}+A_-\hat{\mathbf e}^{(-1,{\rm m})}_{\sigma}e^{-iK_zz}, & |z|<d_{\rm NL}/2,\\
T_\sigma\hat{\mathbf e}^{(+1,{\rm v})}_{\sigma}e^{iq_zz}, & z>d_{\rm NL}/2,
\end{cases}
\end{aligned}
\label{S-asyprofile}
\end{equation}
where $\hat{\mathbf e}^{(f,{\rm v})}_\sigma$ and $\hat{\mathbf e}^{(f,{\rm m})}_\sigma$ are the unit vectors of Eq. \eqref{S-TETM} in vacuum and in the medium. For TE, $\hat{\mathbf e}^{(f)}_{s}=\hat{\mathbf s}$ for both media, while for TM, $\hat{\mathbf p}^{(f,{\rm v})}=(fq_z\hat{\bm\kappa}_\perp-k_\perp\hat{\bf e}_{z})/k_0$ and $\hat{\mathbf p}^{(f,{\rm m})}=(fK_z\hat{\bm\kappa}_\perp-k_\perp\hat{\bf e}_{z})/(\sqrt{\eL}k_0)$. Continuity of the tangential electric and magnetic fields reduces the vector boundary conditions, separately for each polarization, to a scalar matching problem.

We drop the index $\sigma$ and let $\varphi=K_zd_{\rm NL}$, $\theta=q_zd_{\rm NL}$. At the entrance face, the incident wave, of unit amplitude at $z=0$, has amplitude $e^{-i\theta/2}$. Each round trip multiplies the interior forward wave by $r'^2e^{2i\varphi}$, and the sum over all round trips gives, at the entrance face,
\begin{equation}
A_+e^{-i\varphi/2}=te^{-i\theta/2}\sum_{j=0}^{\infty}\bigl(r'^2e^{2i\varphi}\bigr)^{j}=\frac{te^{-i\theta/2}}{D},\qquad D=1-r'^2e^{2i\varphi}.
\end{equation}
At the exit face the backward wave is the reflection of the forward one, $A_-e^{-i\varphi/2}=r'A_+e^{i\varphi/2}$, the transmitted wave is $Te^{i\theta/2}=t'A_+e^{i\varphi/2}$, and the reflected wave is $Re^{i\theta/2}=re^{-i\theta/2}+t'A_-e^{i\varphi/2}$. With $r=-r'$ and $tt'=1-r'^2$,
\begin{equation}
\begin{aligned}
T_\sigma=\frac{t_\sigma t_\sigma'e^{i\varphi}}{D_\sigma}e^{-i\theta}, \qquad
R_\sigma=-\frac{r_\sigma'(1-e^{2i\varphi})}{D_\sigma}e^{-i\theta},\qquad A_+\equiv\mathcal A_\sigma=\frac{t_\sigma e^{i(\varphi-\theta)/2}}{D_\sigma}, \qquad A_-\equiv\mathcal B_\sigma=\rho_\sigma\mathcal A_\sigma,
\end{aligned}
\label{S-allfour}
\end{equation}
with $D_\sigma=1-r_\sigma'^{2}e^{2i\varphi}$ and the single-reflection factor $\rho_\sigma=r'_\sigma e^{i\varphi}$. 

The field operator is expanded in the radiative scattering in-modes, normalized to the vacuum channels, 
\begin{equation}
\hat{\mathbf E}^{(+)}(\mathbf r,t)=i\int d^{2}\kperp\sum_{\sigma,n}\sqrt{\frac{\hbar\omega}{2\varepsilon_0}}\frac{\hat a^{\rm in}_{n,\sigma}(\kperp)}{2\pi\sqrt{\mathcal L}}\mathbf E^{\rm asy\text{-}in}_{n,\sigma}(\kperp;\mathbf r)e^{-i\omega t},
\label{S-expandin}
\end{equation}
and analogously on the out-modes with operators $\hat b^{\rm out}_{n,\sigma}$. Guided modes, when present, lie outside the vacuum radiation continuum and do not couple directly to propagating far-field channels in a translationally invariant planar structure. For a normally incident plane-wave pump, transverse-momentum conservation imposes \(\mathbf k_{\perp,S}=-\mathbf k_{\perp,I}\). Hence, in degenerate SPDC, the two photons have equal transverse-wavevector magnitudes. In this case, a guided mode cannot be paired with a radiative mode satisfying the same transverse-momentum constraint. Pairs with both photons in guided modes are also generated, but they do not reach the far field and do not contribute to the detected rates. For wave packets of in-modes only the unit incoming waves survive as $t\to-\infty$, and for out-modes only the unit outgoing waves survive as $t\to+\infty$. In both limits the expansion must coincide with the free-channel quantization \eqref{S-Eop}, so that \cite{liscidini2012asymptotic}
\begin{equation}
[\hat a^{\rm in}_{n,\sigma}(\kperp),\hat a^{{\rm in}\dagger}_{n',\sigma'}(\kperpp)]=[\hat b^{\rm out}_{n,\sigma}(\kperp),\hat b^{{\rm out}\dagger}_{n',\sigma'}(\kperpp)]=\delta_{nn'}\delta_{\sigma\sigma'}\delta^{2}(\kperp-\kperpp).
\label{S-canonical}
\end{equation}

\subsection{Operators for the interior field}\label{suppTOC7}
\label{S-interior}

Inside the stack, each in-mode is the superposition of interior plane waves of Eq. \eqref{S-asyprofile} or of its mirror image. Expanding the interior field on these plane waves with the medium normalization,
\begin{equation}
\hat{\mathbf E}^{(+)}\Bigr|_{\rm NL}=i\int d^{2}\kperp\sum_{f,\sigma}\sqrt{\frac{\hbar\omega}{2\varepsilon_0\eL}}\frac{\hat a^{\rm NL}_{\kperp,f,\sigma}}{2\pi\sqrt{\mathcal L}}\hat{\mathbf e}^{(f,{\rm m})}_\sigma e^{i(\kperp\cdot\mathbf r_\perp+fK_zz-\omega t)},
\label{S-interiorfield}
\end{equation}
and matching it with the restriction of Eq. \eqref{S-expandin} plane wave by plane wave (the plane waves are linearly independent) gives
\begin{equation}
\begin{bmatrix}\hat a^{\rm NL}_{+,\sigma}\\ \hat a^{\rm NL}_{-,\sigma}\end{bmatrix}=\sqrt{\eL}\,\mathcal W_\sigma\begin{bmatrix}\hat a^{\rm in}_{{\rm L},\sigma}\\ \hat a^{\rm in}_{{\rm R},\sigma}\end{bmatrix},\qquad\mathcal W_\sigma=\begin{bmatrix}\mathcal A_\sigma&\mathcal B_\sigma\\ \mathcal B_\sigma&\mathcal A_\sigma\end{bmatrix}.
\label{S-Wmap}
\end{equation}
Therefore, the interior operators are not canonical
\begin{equation}
[\hat a^{\rm NL}_{f,\sigma},\hat a^{{\rm NL}\dagger}_{f',\sigma'}]=\delta_{\sigma\sigma'}\,\eL(\mathcal W_\sigma\mathcal W^\dagger_\sigma)_{ff'}\,\delta^{2}(\kperp-\kperpp),
\end{equation}
with, for a lossless slab in the propagating sector,
\begin{equation}
\eL\mathcal W_\sigma\mathcal W_\sigma^\dagger=\frac{\eL t_\sigma^2}{|D_\sigma|^2}\begin{bmatrix}1+r'^2_\sigma&2r'_\sigma\cos\varphi\\2r'_\sigma\cos\varphi&1+r'^2_\sigma\end{bmatrix},
\label{S-CNLmatrix}
\end{equation}
where we used $|\mathcal B_\sigma|=|r'_\sigma||\mathcal A_\sigma|$, $\mathcal A_\sigma\mathcal B^*_\sigma+\mathcal B_\sigma\mathcal A^*_\sigma=2r'_\sigma\cos\varphi|\mathcal A_\sigma|^2$ and $|\mathcal A_\sigma|^2=t_\sigma^2/|D_\sigma|^2$. This matrix encodes the Fabry--P\'erot enhancement or suppression of the field inside the stack, which would be lost if the interior plane waves were quantized as independent canonical modes.

The same interior operators can be expressed in terms of the asymptotic out-operators $\hat b^{\rm out}_{{\rm L},\sigma}$ and $\hat b^{\rm out}_{{\rm R},\sigma}$, which annihilate a photon leaving the stack through the left or the right face. These are the natural operators for the detected pairs. The in- and out-operators are related by the scattering matrix of the slab,
\begin{equation}
\begin{bmatrix}\hat b^{\rm out}_{{\rm L},\sigma}\\ \hat b^{\rm out}_{{\rm R},\sigma}\end{bmatrix}=\mathbb S_\sigma\begin{bmatrix}\hat a^{\rm in}_{{\rm L},\sigma}\\ \hat a^{\rm in}_{{\rm R},\sigma}\end{bmatrix},\qquad
\mathbb S_\sigma=\begin{bmatrix}R_\sigma&T_\sigma\\ T_\sigma&R_\sigma\end{bmatrix},
\label{S-Smat}
\end{equation}
which is unitary for a lossless slab in the propagating sector. Inverting Eq. \eqref{S-Smat} with $\mathbb S^{-1}_\sigma=\mathbb S^\dagger_\sigma$ and inserting the result in Eq. \eqref{S-Wmap} gives
\begin{equation}
\begin{bmatrix}\hat a^{\rm NL}_{+,\sigma}\\ \hat a^{\rm NL}_{-,\sigma}\end{bmatrix}=\sqrt{\eL}\,\mathcal O_\sigma\begin{bmatrix}\hat b^{\rm out}_{{\rm L},\sigma}\\ \hat b^{\rm out}_{{\rm R},\sigma}\end{bmatrix},\qquad
\mathcal O_\sigma=\mathcal W_\sigma\mathbb S^\dagger_\sigma=\begin{bmatrix}\mathcal B^*_\sigma&\mathcal A^*_\sigma\\ \mathcal A^*_\sigma&\mathcal B^*_\sigma\end{bmatrix}.
\label{S-Omap}
\end{equation}
The second equality follows from the explicit forms of $\mathcal A_\sigma$, $\mathcal B_\sigma$, $R_\sigma$ and $T_\sigma$, with $t_\sigma t'_\sigma=1-r'^2_\sigma$. The Hermitian conjugate of Eq. \eqref{S-Omap} gives
\begin{equation}
\hat a^{{\rm NL}\dagger}_{+,\sigma}=\sqrt{\eL}\left(\mathcal A_\sigma\hat b^{{\rm out}\dagger}_{{\rm R},\sigma}+\mathcal B_\sigma\hat b^{{\rm out}\dagger}_{{\rm L},\sigma}\right),\qquad
\hat a^{{\rm NL}\dagger}_{-,\sigma}=\sqrt{\eL}\left(\mathcal A_\sigma\hat b^{{\rm out}\dagger}_{{\rm L},\sigma}+\mathcal B_\sigma\hat b^{{\rm out}\dagger}_{{\rm R},\sigma}\right),
\label{S-aNLdag}
\end{equation}
{\it i.e.}, a photon created in an interior wave leaves the stack through the face toward which it propagates with amplitude $\sqrt{\eL}\,\mathcal A_\sigma$, and through the opposite face with amplitude $\sqrt{\eL}\,\mathcal B_\sigma$.

% =====================================================================
\section{Boundary conditions applied to the pump field}\label{suppTOC8}
\label{S-pump}

Here we solve the classical boundary-value problem for the pump, which gives the amplitudes $E^\pm$ of the forward and backward pump waves entering Eq. \eqref{pump} of the main text, including multiple reflections and, through the complex index $\tilde n_{\rm L}$, absorption. The field convention introduced here is also used in Sec. \ref{S-counting} to express the rates in terms of the pump power.

At normal incidence the pump field is tangential to the interfaces and the boundary problem is the same for any polarization, so that the polarization vector $a\hat{\bf e}_x+b\hat{\bf e}_y$ factors out. With ${\bf E}_{\rm P}=2{\rm Re}\left\{{\bf E}^{\rm (P)}e^{-i\omega^{\rm (P)}t}\right\}$, ${\bf E}^{\rm (P)}=E^{\rm IN}_{\rm VAC}(a\hat{\bf e}_x+b\hat{\bf e}_y)\mathcal E(z)$, and $\tilde z=z+d_{\rm NL}/2$,
\begin{equation}
\mathcal E=\begin{cases}
e^{ik^{\rm (P)}\tilde z}+r_{\rm P}e^{-ik^{\rm (P)}\tilde z}, & \tilde z<0,\\
E^+e^{i\gamma\tilde z}+E^-e^{-i\gamma\tilde z}, & 0<\tilde z<d_{\rm NL},\\
t_{\rm P}e^{ik^{\rm (P)}(\tilde z-d_{\rm NL})}, & \tilde z>d_{\rm NL},
\end{cases}
\end{equation}
with $k^{\rm (P)}=\omega^{\rm (P)}/c$ and $\gamma=k^{\rm (P)}\tilde n_{\rm L}$. Continuity of the tangential electric and magnetic fields at the two faces gives
\begin{equation}
\begin{aligned}
1+r_{\rm P}&=E^++E^-, & 1-r_{\rm P}&=\tilde n_{\rm L}(E^+-E^-),\\
t_{\rm P}&=E^+e^{i\Phi}+E^-e^{-i\Phi}, & t_{\rm P}&=\tilde n_{\rm L}(E^+e^{i\Phi}-E^-e^{-i\Phi}),
\end{aligned}
\end{equation}
with $\Phi=\gamma d_{\rm NL}$, whence
\begin{equation}
\begin{aligned}
E^+=\frac{\mathfrak t_{\rm P}}{D^{\rm (P)}},\qquad E^-=\frac{\mathfrak r'_{\rm P}e^{2i\Phi}\mathfrak t_{\rm P}}{D^{\rm (P)}},\qquad t_{\rm P}=\frac{\mathfrak t_{\rm P}\mathfrak t'_{\rm P}e^{i\Phi}}{D^{\rm (P)}}, \qquad r_{\rm P}=-\frac{\mathfrak r'_{\rm P}(1-e^{2i\Phi})}{D^{\rm (P)}},
\end{aligned}
\label{S-pumpsol}
\end{equation}
with $\mathfrak t_{\rm P}=2/(1+\tilde n_{\rm L})$, $\mathfrak t'_{\rm P}=2\tilde n_{\rm L}/(1+\tilde n_{\rm L})$, $\mathfrak r'_{\rm P}=(\tilde n_{\rm L}-1)/(\tilde n_{\rm L}+1)$ and $D^{\rm (P)}=1-\mathfrak r'^2_{\rm P}e^{2i\Phi}$. Referred to the center of the stack, $\mathcal E(z)=E^+e^{i\Phi/2}e^{i\gamma z}+E^-e^{-i\Phi/2}e^{-i\gamma z}$, Eq. \eqref{pump} of the main text.

% =====================================================================
\section{Derivation of the pair Hamiltonian}\label{suppTOC9}
\label{S-hamiltonian}

This section derives the pair Hamiltonian of Eq. \eqref{HNL} of the main text and the structure of its kernel outlined in Sec. \ref{ham}. For a classical, undepleted pump, we keep the pair-creation terms within the rotating-wave approximation, write the coupling inside the stack in terms of polarization overlaps and of longitudinal structure factors, evaluated in Secs. \ref{S-overlaps} and \ref{S-polingsums}, and change basis to the out-operators with Eq. \eqref{aNLdag}.

\subsection{Difference-frequency terms and rotating-wave approximation}\label{suppTOC10}

In the ${\bf D}$-field formulation of nonlinear quantum optics \cite{hillery1984quantization,sipe2004,liscidini2012asymptotic}, the second-order part of the Hamiltonian of a dispersionless medium is, to first order in $\chi^{(2)}$ and in terms of the linear fields,
\begin{equation}
\hat{\mathcal H}_{\rm NL}=-\frac{\varepsilon_0}{3}\sum_{n=1}^{N}\int d^3\mathbf r\,w_n(z)\chi^{(n)}_{ijk}\hat E_{{\rm TOT},i}\hat E_{{\rm TOT},j}\hat E_{{\rm TOT},k}.
\label{S-HNL3}
\end{equation}
The three terms linear in the pump coincide by full permutation symmetry, and, writing the contraction with the pump index first [see Eq. \eqref{S-fullperm}], they give
\begin{equation}
-\varepsilon_0\sum_{n=1}^{N}\int d^3\mathbf r\,w_n\chi^{(n)}_{pqr}E_{{\rm P},p}\hat E_q\hat E_r.
\end{equation}
The integrand contains terms oscillating as $e^{\pm i(\omega^{\rm (P)}-2\omega)t}$, $e^{\pm i\omega^{\rm (P)}t}$ and $e^{\pm i(\omega^{\rm (P)}+2\omega)t}$. For $\omega^{\rm (P)}=2\omega$ only the first are stationary. Therefore, dropping the others (rotating-wave approximation) yields
\begin{equation}
\hat{\mathcal H}_{\rm NL}=-\varepsilon_0\sum_{n=1}^{N}\int d^3\mathbf r\,w_n(z)\chi^{(n)}_{pqr}E^{\rm (P)}_p(z)e^{-i\omega^{\rm (P)}t}\hat E^{(-)}_q\hat E^{(-)}_r+{\rm h.c.}
\label{S-HDFG}
\end{equation}

\subsection{Coupling Hamiltonian inside the nonlinear stack}\label{suppTOC11}

Substituting the Hermitian conjugate of Eq. \eqref{S-interiorfield} (the medium unit vectors are real in the radiative sector) and the pump into Eq. \eqref{S-HDFG}, the pair-creation part is the product of (i) the prefactor $\hbar\omega/[2\eL(2\pi)^2\mathcal L]$, (ii) the transverse momentum conservation $(2\pi)^2\delta^{(2)}(\kperp+\kperpp)$, since the normally incident pump does not depend on $\mathbf r_\perp$, (iii) the time factor $e^{-i\omega^{\rm (P)}t}e^{2i\omega t}=1$, and (iv) the longitudinal factor
\begin{equation}
E^{\rm IN}_{\rm VAC}\sum_{n=1}^N\int_{z_{n-1}}^{z_n}dz\,\mathcal E(z)e^{-i(f+f')K_zz}\chi^{(n)}_{pqr}J_pe_qe'_r,
\end{equation}
with $\mathbf J=a\hat{\bf e}_x+b\hat{\bf e}_y$, $\mathbf e=\hat{\mathbf e}^{(f,{\rm m})}_\sigma(\kperp)$ and $\mathbf e'=\hat{\mathbf e}^{(f',{\rm m})}_{\sigma'}(-\kperp)$. By Eq. \eqref{poling} of the main text, $\chi^{(n)}_{pqr}J_pe_qe'_r=\chi_\parallel(s^{\rm alt}_n\Theta_\parallel+\zeta\Theta_z)$, with the polarization overlaps
\begin{equation}
\begin{aligned}
\Theta_\parallel^{(f\sigma),(f'\sigma')}&=\frac{1}{\chi_\parallel}\sum_{q,r\in\{x,y\}}(a\chi_{xqr}+b\chi_{yqr})e_qe'_r,\\
\zeta\Theta_z^{(f\sigma),(f'\sigma')}&=\frac{1}{\chi_\parallel}\sum_{z\in(q,r)}(a\chi_{xqr}+b\chi_{yqr})e_qe'_r .
\end{aligned}
\label{S-Thetadef}
\end{equation}
The sum over the slabs gives $E^{\rm IN}_{\rm VAC}\chi_\parallel d_{\rm NL}[\Theta_\parallel S^{(m)}_{\rm alt}+\zeta\Theta_zS^{(m)}_{\rm uni}]$ with $m=f+f'$ and the longitudinal structure factors
\begin{equation}
S^{(m)}_{\rm type}=\frac{1}{d_{\rm NL}}\sum_{n=1}^{N}s^{\rm type}_n\int_{z_{n-1}}^{z_n}dz\,\mathcal E(z)e^{-imK_zz}.
\label{S-Sdef}
\end{equation}
Collecting (i)-(iv),
\begin{equation}
\hat{\mathcal H}_{\rm NL}=\hbar\!\int\! d^2\kperp d^2\kperpp\sum_{f\sigma,f'\sigma'}g^{(f\sigma),(f'\sigma')}\hat a^{{\rm NL}\dagger}_{\kperp,f,\sigma}\hat a^{{\rm NL}\dagger}_{\kperpp,f',\sigma'}+{\rm h.c.},
\end{equation}
where
\begin{equation}
g^{(f\sigma),(f'\sigma')}=\mathcal N_0\chi_\parallel\delta^{(2)}(\kperp+\kperpp)\bigl[\Theta_\parallel S^{(f+f')}_{\rm alt}+\zeta\Theta_zS^{(f+f')}_{\rm uni}\bigr],
\label{S-gdef}
\end{equation}
and $\mathcal N_0=\omega E^{\rm IN}_{\rm VAC}d_{\rm NL}/(2\eL\mathcal L)$.

\subsection{Basis change to the out-operators}\label{suppTOC12}

After inserting Eq. \eqref{aNLdag} of the main text for both creation operators, the kernel of Eq. \eqref{HNL} of the main text reads
\begin{equation}
\mathcal G^{(n\sigma),(n'\sigma')}=\eL\mathcal A_\sigma\mathcal A_{\sigma'}\sum_{f,f'=\pm1}\rho_\sigma^{1-\delta_{f\xi_n}}\rho_{\sigma'}^{1-\delta_{f'\xi_{n'}}}g^{(f\sigma),(f'\sigma')},
\label{S-Gkernel}
\end{equation}
with $\mathcal A_\sigma$ and $\rho_\sigma$ evaluated at $k'_\perp=k_\perp$. Exchanging the two photons swaps the unit vectors in Eq. \eqref{S-Thetadef}, which is symmetric because $\chi_{pqr} = \chi_{prq}$, while the longitudinal structure factors depend on $f, f'$ only through $f + f'$. Hence $\mathcal{G}^{(n\sigma),(n'\sigma')}(\mathbf k_\perp, \mathbf k'_\perp) = \mathcal{G}^{(n'\sigma'),(n\sigma)}(\mathbf k'_\perp, \mathbf k_\perp)$ and $M^{(n',n)}_{\sigma'\sigma}(-\mathbf k_\perp) = M^{(n,n')}_{\sigma\sigma'}(\mathbf k_\perp)$, the exchange symmetry used in Sec. \ref{S-counting}.

% =====================================================================
\section{Derivation of the polarization overlaps}\label{suppTOC13}
\label{S-overlaps}

Here we evaluate the polarization overlaps of Eq. \eqref{S-Thetadef}, {\it i.e.}, the contractions of the pump-weighted $\hat\chi^{(2)}$ tensor with the unit vectors of the two photons, which enter the kernel of Eq. \eqref{HNL} of the main text. They show that the pump polarization enters the matrix $M$ of Eq. \eqref{M} only through $c_{\rm P}$, $s_{\rm P}$, $c_{\rm P}^{(z)}$ and $s_{\rm P}^{(z)}$, and provide the direction-dependent factors of the amplitudes listed in Table \ref{summary}.

With $c=\cos\beta$ and $s=\sin\beta$, the in-plane contraction is $\Theta_\parallel=a(e_xe'_x-e_ye'_y)-b(e_xe'_y+e_ye'_x)$, and the contraction with the elements carrying one $z$ index is $\Theta_z=e_z(\mathbf J\cdot\mathbf e'_\perp)+e'_z(\mathbf J\cdot\mathbf e_\perp)$, with $\mathbf J\cdot\mathbf v_\perp=av_x+bv_y$. The interior unit vectors of the photon at $\kperp$ are $\hat{\mathbf s}=-s\hat{\bf e}_x+c\hat{\bf e}_y$ and $\hat{\mathbf p}^{(f,{\rm m})}=\left[f\bar K(c\hat{\bf e}_x+s\hat{\bf e}_y)-\kappa\hat{\bf e}_z\right]/\sqrt{\eL}$, and those of its partner are $s\hat{\bf e}_x-c\hat{\bf e}_y$ and $-\left[f'\bar K(c\hat{\bf e}_x+s\hat{\bf e}_y)+\kappa\hat{\bf e}_z\right]/\sqrt{\eL}$. Block by block,
\begin{itemize}
\item $ss$: $e_xe'_x-e_ye'_y=\cos2\beta$ and $e_xe'_y+e_ye'_x=\sin2\beta$, so that $\Theta_\parallel=c_{\rm P}$, while $\Theta_z=0$;
\item $pp$: both in-plane products carry $-ff'\bar K^2/\eL$, so that $
\Theta_\parallel
=-ff'\bar K^2c_{\rm P}/\varepsilon_{\rm L}'
$, and with $e_z=e'_z=-\kappa/\sqrt{\eL}$, $\mathbf J\cdot\mathbf e_\perp=f\bar Kc_{\rm P}^{(z)}/\sqrt{\eL}$ and $\mathbf J\cdot\mathbf e'_\perp=-f'\bar Kc_{\rm P}^{(z)}/\sqrt{\eL}$, $\Theta_z=(f'-f)\kappa\bar Kc_{\rm P}^{(z)}/\eL$;
\item $sp$: $\Theta_\parallel=f'\bar Ks_{\rm P}/\sqrt{\eL}$ and, with $\mathbf J\cdot\mathbf e_\perp=-s_{\rm P}^{(z)}$, $\Theta_z=\kappa s_{\rm P}^{(z)}/\sqrt{\eL}$;
\item $ps$: $\Theta_\parallel=f\bar Ks_{\rm P}/\sqrt{\eL}$ and, with $\mathbf J\cdot\mathbf e'_\perp=s_{\rm P}^{(z)}$, $\Theta_z=-\kappa s_{\rm P}^{(z)}/\sqrt{\eL}$.
\end{itemize}
The pump functions are simply defined through orthogonal transformations,
\begin{equation}
\begin{bmatrix}c_{\rm P}\\ s_{\rm P}\end{bmatrix}=\mathcal U(2\beta)\begin{bmatrix}a\\ b\end{bmatrix},\qquad\begin{bmatrix}c_{\rm P}^{(z)}\\ s_{\rm P}^{(z)}\end{bmatrix}=\mathcal U(\beta)\begin{bmatrix}a\\ -b\end{bmatrix},
\label{S-pumpfun}
\end{equation}
so that $|c_{\rm P}|^2+|s_{\rm P}|^2=|c_{\rm P}^{(z)}|^2+|s_{\rm P}^{(z)}|^2=1$ for every $\beta$, given the normalization $|a|^2+|b|^2=1$, and where
\begin{equation}
    \mathcal{U}(\theta)=\left[\begin{matrix}
        \cos\theta & -\sin\theta\\
        \sin\theta & \cos\theta
    \end{matrix}\right].
\end{equation}

% =====================================================================
\section{Derivation of longitudinal structure factors and poling sums}\label{suppTOC14}
\label{S-polingsums}

This section derives the longitudinal structure factors of Eqs. \eqref{Sm} and \eqref{Ddef} of the main text, which carry the whole dependence of the kernel on the poling sequence and on the forward and backward pump waves. We sum the contributions of the slabs in closed form, for both alternating and uniform signs, and obtain the expressions that underlie the quasi-phase-matching condition stated in Sec. \ref{ham} and the phase-matching analysis of Sec. \ref{brightness}.

With the center-referenced pump, Eq. \eqref{S-Sdef} splits into the forward and backward pump components,
\begin{equation}
S^{(m)}_{\rm type}=\sum_\pm E^\pm e^{\pm i\Phi/2}\frac{1}{d_{\rm NL}}\sum_{n=1}^Ns^{\rm type}_n\int_{z_{n-1}}^{z_n}dz\,e^{i\Delta^\pm z},\quad\Delta^\pm=\pm\gamma-mK_z.
\end{equation}
The center of slab $n$ is $\bar z_n=(n-\frac{N+1}{2})d_{\rm TMD}$, and $\int_{z_{n-1}}^{z_n}dz\,e^{i\Delta z}=d_{\rm TMD}e^{i\Delta\bar z_n}\sinc(\Delta d_{\rm TMD}/2)$, which gives Eq. \eqref{Sm} of the main text with $D_{\rm type}(\Delta)=\sinc(\Delta d_{\rm TMD}/2)\Pi_{\rm type}(\Delta)$ and
\begin{equation}
\Pi_{\rm type}(\Delta)=\frac1N\sum_{n=1}^{N}s^{\rm type}_ne^{i\Delta\bar z_n}.
\label{S-Pidef}
\end{equation}
With $x=\Delta d_{\rm TMD}/2$, the sums are geometric series,
\begin{equation}
\begin{aligned}
\sum_{n=1}^Ne^{2ix(n-\frac{N+1}{2})}&=\frac{\sin Nx}{\sin x},\\
\sum_{n=1}^{N}(-1)^{n-1}e^{2ix(n-\frac{N+1}{2})}&=\frac{e^{-iNx}-(-1)^Ne^{iNx}}{2\cos x},
\end{aligned}
\end{equation}
so that
\begin{equation}
\begin{aligned}
\Pi_{\rm uni}(\Delta)&=\frac{\sin(N\Delta d_{\rm TMD}/2)}{N\sin(\Delta d_{\rm TMD}/2)},\\
\Pi_{\rm alt}(\Delta)&=\frac{-i\sin(N\Delta d_{\rm TMD}/2)}{N\cos(\Delta d_{\rm TMD}/2)}\quad(N\ {\rm even}),\\
\Pi_{\rm alt}(\Delta)&=\frac{\cos(N\Delta d_{\rm TMD}/2)}{N\cos(\Delta d_{\rm TMD}/2)}\hspace{0.8cm}(N\ {\rm odd}).
\end{aligned}
\label{S-Pi}
\end{equation}

% =====================================================================
\section{Closed-form expressions of the amplitudes of the main text}\label{suppTOC15}
\label{S-amplitudes}

This section derives the closed forms of the seven amplitudes of Eq. \eqref{M}, listed in Table \ref{summary} of the main text, by combining the channel weights of Eq. \eqref{aNLdag}, the polarization overlaps of Sec. \ref{S-overlaps} and the structure factors of Sec. \ref{S-polingsums}. Their on-axis limit yields the pump-selected state $\ket{B_{\rm P}}$ of Eq. \eqref{BP}, common to all exit configurations, which serves as the target state in Sec. \ref{results}.

\subsection{Derivation of Table \ref{summary}}\label{suppTOC16}

By Eqs. \eqref{S-gdef} and \eqref{S-Gkernel}, each amplitude of Eq. \eqref{M} of the main text is a sum over the four pairs of interior directions, $(f,f')=(+,+)$, $(+,-)$, $(-,+)$ and $(-,-)$, with $m=2$, 0, 0 and $-2$,
\begin{equation}
\frac{a_{\sigma\sigma'}}{P_{\sigma\sigma'}}=\sum_{f,f'=\pm1}\epsilon_{ff'}w^{(n)}_{\sigma,f}w^{(n')}_{\sigma',f'}\mathsf A_{f+f'},
\label{S-dirsum}
\end{equation}
and analogously for $b_{\sigma\sigma'}$ with $\mathsf U_{f+f'}$, where $P_{\sigma\sigma'}$ are the prefactors of Table \ref{summary} of the main text. The three factors are (i) the channel weights $w^{(n)}_{\sigma,f}=\rho_\sigma^{1-\delta_{f\xi_n}}$, equal to 1 if the interior direction $f$ already points to the exit face of channel $n$ and to $\rho_\sigma$ if the wave reaches it after one internal reflection, (ii) the direction factor $\epsilon_{ff'}$, {\it i.e.}, the dependence of the polarization overlaps on $f$ and $f'$ ($\epsilon_{ff'}=1$ for $a_{ss}$ and $b_{sp}$, $-1$ for $b_{ps}$, $ff'$ for $a_{pp}$, $f'$ for $a_{sp}$, $f$ for $a_{ps}$, and $f'-f$ for $b_{pp}$), (iii) the longitudinal structure factor. For example, for $a_{ss}$ in FF the products of weights are $1$, $\rho_s$, $\rho_s$ and $\rho_s^2$, which gives $\mathsf A_2+2\rho_s\mathsf A_0+\rho_s^2\mathsf A_{-2}$. For $a_{pp}$ in FB, the photon exiting to the right has weights $(1,\rho_p)$ for $f=(+,-)$ and its partner $(\rho_p,1)$, so that $\epsilon_{ff'}=ff'$ gives $\rho_p(\mathsf A_2+\mathsf A_{-2})-(1+\rho_p^2)\mathsf A_0$. For $b_{pp}$, $\epsilon_{ff'}=f'-f$ vanishes unless $f\neq f'$, so that eventually only $\mathsf U_0$ contributes.

\subsection{On-axis limit}\label{suppTOC17}

For $\kappa\to0$, Eq. \eqref{S-fresnel} gives $t_p=t_s$ and $r'_p=-r'_s$, hence $\mathcal A_p=\mathcal A_s$, $\rho_p=-\rho_s$, $\bar K^2/\eL=1$ and $P_{pp}=-P_{ss}=-P_{\rm mix}$, while the out-of-plane amplitudes vanish linearly in $\kappa$. Table \ref{summary} then gives
\begin{equation}
\begin{aligned}
{\rm FF:}&\quad a_{pp}=-a_{ss},\quad a_{sp}=a_{ps}=a_{ss},\\
{\rm BB:}&\quad a_{pp}=-a_{ss},\quad a_{sp}=a_{ps}=-a_{ss},\\
{\rm FB:}&\quad \hspace{0.3cm}a_{pp}=a_{ss},\quad a_{ps}=-a_{sp}=a_{ss}.
\end{aligned}
\label{S-onaxisamps}
\end{equation}
Therefore, the kernel $\check M=\mathcal F_{\xi_n}M\mathcal F_{\xi_{n'}}$ takes the same form for every output configuration, 
\begin{equation}
\check M=a_{ss}\left[\begin{matrix}-c_{\rm P}&s_{\rm P}\\ s_{\rm P}&c_{\rm P}\end{matrix}\right]. 
\end{equation}
Finally, Eq. \eqref{labmap} of the main text gives
\begin{equation}
M^{\rm lab}=a_{ss}\begin{bmatrix}a&-b\\-b&-a\end{bmatrix},\qquad\mathbf m=\sqrt2a_{ss}\bigl(a\ket{\Phi^-}-b\ket{\Psi^+}\bigr),
\end{equation}
where $a,b$ are the components of the pump polarization. This is the on-axis state, Eq. \eqref{BP} of the main text.

% =====================================================================
\section{Modeling of the collection optics}\label{suppTOC18}
\label{S-detection}

Here we derive Eq. \eqref{labmap} of the main text, which refers the polarization of both photons to the fixed laboratory axes of the polarization analyzers. Modeling the collection objective as an ideal aplanatic and lossless element with equal transmission for $p$ and $s$, we show that this map preserves the norm of the pair amplitudes, so that the rates follow directly from $M$, while fidelities and density matrices are evaluated from $M^{\rm lab}$.

A photon with transverse wavevector $\kperp=k_0\kappa\hat{\boldsymbol\rho}$, $\hat{\boldsymbol\rho}=\cos\beta\hat{\bf e}_x+\sin\beta\hat{\bf e}_y$, that leaves the stack through face $n$ propagates along $\hat{\mathbf k}_n=\kappa\hat{\boldsymbol\rho}+\xi_n\sqrt{1-\kappa^2}\,\hat{\mathbf e}_z$, with TE and TM polarization vectors $\hat{\mathbf s}=\hat{\mathbf e}_z\times\hat{\boldsymbol\rho}$ and $\hat{\mathbf p}^{(\xi_n,{\rm v})}=\hat{\mathbf s}\times\hat{\mathbf k}_n$. An ideal aplanatic objective \cite{richards1959electromagnetic,novotny2006principles} collimates it through the proper rotation $\mathsf R_n$ about $\hat{\mathbf s}$ that maps $\hat{\mathbf k}_n$ onto $\xi_n\hat{\mathbf e}_z$. Hence $\mathsf R_n\hat{\mathbf s}=\hat{\mathbf s}$ and, since proper rotations preserve cross products, $\mathsf R_n\hat{\mathbf p}^{(\xi_n,{\rm v})}=(\mathsf R_n\hat{\mathbf s})\times(\mathsf R_n\hat{\mathbf k}_n)=\xi_n\hat{\mathbf s}\times\hat{\mathbf e}_z=\xi_n\hat{\boldsymbol\rho}$. With the polarization index ordered as $(p,s)$, the laboratory $(x,y)$ components of the collimated vectors are the columns of
\begin{equation}
\mathcal Q_n=\mathcal U(\beta)\mathcal F_{\xi_n},\qquad
\mathcal U(\beta)=\left[\begin{matrix}\cos\beta&-\sin\beta\\ \sin\beta&\cos\beta\end{matrix}\right],\qquad
\mathcal F_{\xi_n}=\left[\begin{matrix}\xi_n&0\\ 0&1\end{matrix}\right].
\label{S-Qmap}
\end{equation}
For the partner at $-\kperp$, both $\hat{\boldsymbol\rho}$ and $\hat{\mathbf s}$ change sign, so that its map is $-\mathcal Q_{n'}$. The ideal, lossless objective acts mode by mode on the creation operators,
\begin{equation}
\hat b^{{\rm out}\dagger}_{\kperp,n,\sigma}\mapsto\sum_j[\mathcal Q_n]_{j\sigma}\,\hat c^\dagger_{\kperp,n,j},\qquad
\hat b^{{\rm out}\dagger}_{-\kperp,n',\sigma'}\mapsto-\sum_l[\mathcal Q_{n'}]_{l\sigma'}\,\hat c^\dagger_{-\kperp,n',l},
\label{S-objmap}
\end{equation}
with $j,l\in\{x,y\}$, whence
\begin{equation}
M^{\rm lab}=-\mathcal U(\beta)\mathcal F_{\xi_n}M\mathcal F_{\xi_{n'}}\mathcal U^{\rm T}(\beta),
\label{S-labmap}
\end{equation}
{\it i.e.}, Eq. \eqref{labmap} of the main text, so that
\begin{equation}
\ket{\psi_2}=-it\mathcal N_0\int d^2\kperp\sum_{n,n'}\sum_{j,l}M^{{\rm lab},(n,n')}_{jl}(\kperp)\,\hat c^\dagger_{\kperp,n,j}\hat c^\dagger_{-\kperp,n',l}\ket{\rm vac}.
\label{S-psilab}
\end{equation}
Since $\mathcal Q_n$ is orthogonal, the map preserves the photon number of each mode, $\sum_{\sigma}\hat b^{{\rm out}\dagger}_{\kperp,n,\sigma}\hat b^{\rm out}_{\kperp,n,\sigma}\mapsto\sum_{j}\hat c^\dagger_{\kperp,n,j}\hat c_{\kperp,n,j}$, and the norm of the pair amplitudes, $\|M^{\rm lab}\|=\|M\|$.

% =====================================================================
\section{Derivation of the expression for the rates}\label{suppTOC19}
\label{S-counting}

This section derives the polarization density matrix of Eq. \eqref{rhoR} and the pair rate of Eq. \eqref{rate} of the main text, on which the enhancement $\eta_c$ of Eq. \eqref{eta} and the brightness reported in Table \ref{compare} are based. We count the pairs generated to first order in $\hat{\mathcal H}_{\rm NL}$, trace over the directions collected by the aperture, convert the longitudinal box modes into a frequency continuum and integrate over the azimuth, which makes the rate independent of the pump polarization and, once expressed through the pump power, of the beam area.

\subsection{Mean photon number}\label{suppTOC20}

To first order in $\hat{\mathcal H}_{\rm NL}$, $\ket{\psi(t)}\simeq\ket{\rm vac}+\ket{\psi_2}$ with $\ket{\psi_2}=-it\sum_{\mathsf a\mathsf b}\mathcal G_{\mathsf a\mathsf b}\hat b^\dagger_{\mathsf a}\hat b^\dagger_{\mathsf b}\ket{\rm vac}$, where $\mathsf a=(\kperp,n,\sigma)$ and $\sum_{\mathsf a}=\int d^2\kperp\sum_{n,\sigma}$. Wick's theorem and the exchange symmetry give $\langle\psi_2|\psi_2\rangle=2t^2\sum_{\mathsf a\mathsf b}|\mathcal G_{\mathsf a\mathsf b}|^2$, and, since $\hat N\ket{\psi_2}=2\ket{\psi_2}$ with $\hat N=\sum_{\mathsf a}\hat b^\dagger_{\mathsf a}\hat b_{\mathsf a}$,
\begin{equation}
\langle\hat N\rangle=4t^{2}\frac{A_\perp}{(2\pi)^{2}}|\mathcal N_0|^{2}\sum_{n,n'}\int d^{2}\kperp\bigl\|M^{(n,n')}(\kperp)\bigr\|^{2},
\label{S-Nmean}
\end{equation}
where $\delta^{(2)}(0)=\int d^2\mathbf r_\perp/(2\pi)^2=A_\perp/(2\pi)^2$ stems from the square of the momentum-conserving $\delta$ function, with $A_\perp$ the transverse area. By exchange symmetry, the label orders $({\rm R},{\rm L})$ and $({\rm L},{\rm R})$ contribute equally, so that $\langle\hat N\rangle=2(N^{\rm FF}_{\rm pair}+N^{\rm BB}_{\rm pair}+N^{\rm FB}_{\rm pair})$, with $N^{\rm FB}_{\rm pair}$ counting all counter-propagating pairs.

\subsection{Definition of the density matrix}\label{suppTOC21}

The polarization state follows from the two-photon wave function in the detected modes, $\Psi^{(n,n')}_{jl}(\mathbf q_1,\mathbf q_2)=\langle{\rm vac}|\hat c_{\mathbf q_2,n',l}\hat c_{\mathbf q_1,n,j}|\psi_2\rangle$, {\it i.e.}, the amplitude to find one photon at $(\mathbf q_1,n,j)$ and the other at $(\mathbf q_2,n',l)$. The transverse momentum is the only other degree of freedom of the pair, and the polarization density matrix follows by tracing it out. In particular, we have
\begin{equation}
\Psi^{(n,n')}_{jl}=-it\mathcal N_0\left[M^{{\rm lab},(n,n')}_{jl}(\mathbf q_1)+M^{{\rm lab},(n',n)}_{lj}(\mathbf q_2)\right]\delta^{(2)}(\mathbf q_1+\mathbf q_2)=-2it\mathcal N_0M^{{\rm lab},(n,n')}_{jl}(\mathbf q_1)\,\delta^{(2)}(\mathbf q_1+\mathbf q_2),
\label{S-Psi2}
\end{equation}
where we used the exchange symmetry $M^{{\rm lab},(n',n)}_{lj}(-\kperp)=M^{{\rm lab},(n,n')}_{jl}(\kperp)$. The two-photon completeness relation, $(1/2)\sum_{n,n'}\sum_{j,l}\int d^2\mathbf q_1d^2\mathbf q_2\,\hat c^\dagger_{\mathbf q_1,n,j}\hat c^\dagger_{\mathbf q_2,n',l}|{\rm vac}\rangle\langle{\rm vac}|\hat c_{\mathbf q_2,n',l}\hat c_{\mathbf q_1,n,j}$, contains each pair twice. We therefore restrict $(n,n')$ to the three physical configurations FF $=({\rm R},{\rm R})$, BB $=({\rm L},{\rm L})$ and FB $=({\rm R},{\rm L})$, since $({\rm L},{\rm R})$ describes the same FB pairs, with the weight $1/(1+\delta_{nn'})$, so that we have $1/2$ when both photons leave through the same face, where the integration over $\mathbf q_1$ and $\mathbf q_2$ counts every pair twice, and 1 for FB, where the faces distinguish the photons. The partial trace over the momenta collected by the aperture $\Sigma_{\rm NA}=\{\kappa\le{\rm NA}\}$ is then
\begin{equation}
\left[\hat\rho^{(n,n')}_{\rm POL,U}\right]_{jl,j'l'}=\frac{1}{1+\delta_{nn'}}\int_{\Sigma_{\rm NA}}d^2\mathbf q_1\int_{\Sigma_{\rm NA}}d^2\mathbf q_2\,\Psi^{(n,n')}_{jl}(\mathbf q_1,\mathbf q_2)\,\Psi^{(n,n')*}_{j'l'}(\mathbf q_1,\mathbf q_2).
\label{S-ptrace}
\end{equation}
With $[\delta^{(2)}(\mathbf q_1+\mathbf q_2)]^2=\delta^{(2)}(\mathbf q_1+\mathbf q_2)\,\delta^{(2)}(\mathbf 0)$ and $\delta^{(2)}(\mathbf 0)=A_\perp/(2\pi)^2$ for a transverse box of area $A_\perp$, the integral over $\mathbf q_2$ sets $\mathbf q_2=-\mathbf q_1$, which lies in the aperture together with $\mathbf q_1$, and
\begin{equation}
\hat\rho^{(n,n')}_{\rm POL,U}=\frac{4t^{2}}{1+\delta_{nn'}}\frac{A_\perp}{(2\pi)^{2}}|\mathcal N_0|^{2}\int_{\Sigma_{\rm NA}}d^{2}\kperp\,\mathbf m\mathbf m^{\dagger},
\label{S-rhoU}
\end{equation}
where $\mathbf m(\kperp)$ collects the entries of $M^{{\rm lab},(n,n')}(\kperp)$ in the basis $\{xx,xy,yx,yy\}$ and $d^2\kperp=k_0^2\kappa\,d\kappa\,d\beta$. Since $\mathbf m$ depends on $\kperp$, Eq. \eqref{S-rhoU} is in general a mixed state. Its trace is the mean number of pairs emitted into the aperture in configuration $(n,n')$ during $t$. 

\subsection{Definition of the rates per unit bandwidth}\label{suppTOC22}

Eqs. \eqref{S-Nmean} and \eqref{S-rhoU} refer to a single pair of longitudinal box modes at degeneracy, for which the pair number grows as $t^2$. For detection within a spectral band, we restore the frequency continuum. With periodic boundary conditions over the quantization length $\mathcal L$, the longitudinal wavevectors of each vacuum channel are $k_z=2\pi m/\mathcal L$, and at fixed $\kperp$, $\omega=c(k_\perp^2+k_z^2)^{1/2}$. Adjacent modes are therefore spaced by $\delta\omega=2\pi v_z/\mathcal L$, where $v_z=\partial\omega/\partial k_z=c^2k_z/\omega=c\sqrt{1-\kappa^2}$ is the group velocity along $z$, so that each channel has $\mathcal L/(2\pi v_z)$ modes per unit frequency. The term of the Hamiltonian that creates a pair in the modes $(\kperp,\omega_1)$ and $(-\kperp,\omega_2)$ carries $\hbar\mathcal N_0Me^{i\Delta\omega t}$, with $\Delta\omega=\omega_1+\omega_2-\omega^{\rm (P)}$, so that the first-order amplitude contains $I_t(\Delta\omega)=\int_0^tdt'e^{i\Delta\omega t'}=e^{i\Delta \omega t/2}2\sin(\Delta \omega t/2)/\Delta \omega=e^{i\Delta \omega t/2}2\pi\delta(\Delta\omega)$ in place of $t$, where the last equality holds in the distribution sense for $t\to\infty$ \cite{mandelwolf}. Within this same framework, we can say that $|I_t|^2=2\pi t\delta(\Delta\omega){\rm sinc}(\Delta\omega t/2)=2\pi t\delta(\Delta\omega)$, therefore 
\begin{equation}
\sum_{m_2}|I_t(\Delta\omega)|^2=\int d\omega_2\,\frac{\mathcal L}{2\pi v_{z,2}}|I_t(\Delta\omega)|^2=\frac{\mathcal L}{v_{z,2}}\,t.
\label{S-poisson}
\end{equation}
The pair number thus grows linearly in $t$, and the $\omega_2$-dependent factors can be taken at $\Delta\omega=0$ provided they are constant over the width of $|I_t|^2$, which holds for large $t$. The result is the first-order rate, valid while the number of pairs per mode remains small. Converting also the sum over $\omega_1$, the pair rate per unit bandwidth of the photon that leaves through face $n$ is
\begin{equation}
\frac{dR^{(n,n')}}{d\omega_1}=\frac{4}{1+\delta_{nn'}}\frac{A_\perp}{(2\pi)^2}\frac{|\mathcal L\mathcal N_0|^2}{2\pi}\int_{\Sigma_{\rm NA}}d^2\kperp\,\frac{\bigl\|M^{(n,n')}\bigr\|^2}{v_{z,1}v_{z,2}},
\label{S-specrategen}
\end{equation}
where $\mathcal L\mathcal N_0=\omega E^{\rm IN}_{\rm VAC}d_{\rm NL}/(2\eL)$ does not depend on $\mathcal L$, $M^{(n,n')}$ is evaluated at $(\omega_1,\omega^{\rm (P)}-\omega_1)$ (Table \ref{summary} of the main text gives it only at degeneracy, which is used below), and $v_{z,i}=c\sqrt{1-\kappa_i^2}$ with $\kappa_i=ck_\perp/\omega_i$. At degeneracy, $\omega_1=\omega_2=\omega^{\rm (P)}/2$, the two photons share $\kappa$, $v_{z,1}=v_{z,2}=c\sqrt{1-\kappa^2}$, and Eq. \eqref{S-specrategen} becomes
\begin{equation}
\frac{dR^{(n,n')}}{d\omega_1}=\frac{4}{1+\delta_{nn'}}\frac{A_\perp}{(2\pi)^2}\frac{|\mathcal L\mathcal N_0|^2}{2\pi c^2}\int_{\Sigma_{\rm NA}}\frac{d^2\kperp}{1-\kappa^2}\bigl\|M^{(n,n')}\bigr\|^2.
\label{S-specrate}
\end{equation}
The same conversion, applied element by element to Eq. \eqref{S-rhoU}, gives Eq. \eqref{rhoR} of the main text, whose trace is Eq. \eqref{S-specrate}.

The seven amplitudes depend on $\kappa$ only, while the azimuth enters Eq. \eqref{M} of the main text through $(c_{\rm P},s_{\rm P})$, which oscillate as $2\beta$, and $(c_{\rm P}^{(z)},s_{\rm P}^{(z)})$, which oscillate as $\beta$. For a normalized pump polarization, $|a|^2+|b|^2=1$, Eq. \eqref{S-pumpfun} gives $\int_0^{2\pi}d\beta\,|c_{\rm P}|^2=\int_0^{2\pi}d\beta\,|s_{\rm P}|^2=\int_0^{2\pi}d\beta\,|c_{\rm P}^{(z)}|^2=\int_0^{2\pi}d\beta\,|s_{\rm P}^{(z)}|^2=\pi$, and the products of a $2\beta$ and a $\beta$ function integrate to zero. Hence, with $d^2\kperp=k_0^2\kappa\,d\kappa\,d\beta$,
\begin{equation}
\int_{\Sigma_{\rm NA}}\frac{d^2\kperp}{1-\kappa^2}\bigl\|M\bigr\|^2=\pi k_0^2\int_0^{\rm NA}\frac{\kappa\,d\kappa}{1-\kappa^2}\left(|a_{ss}|^2+|a_{pp}|^2+|a_{sp}|^2+|a_{ps}|^2+|b_{pp}|^2+|b_{sp}|^2+|b_{ps}|^2\right),
\label{S-betaint}
\end{equation}
which gives Eq. \eqref{rate} of the main text. Since $\|M^{\rm lab}\|=\|M\|$, the same holds in the laboratory basis. For a plane-wave pump of power $P$ uniformly illuminating the transverse area $A_\perp$, the field convention of Sec. \ref{S-pump}, $\mathbf E_{\rm P}(t)=2{\rm Re}\{\mathbf E^{\rm (P)}e^{-i\omega^{\rm (P)}t}\}$, gives the time-averaged incident intensity $I=2\varepsilon_0c|E^{\rm IN}_{\rm VAC}|^2$, so that $A_\perp|E^{\rm IN}_{\rm VAC}|^2=P/(2\varepsilon_0c)$ and, with $\mathcal L\mathcal N_0=\omega E^{\rm IN}_{\rm VAC}d_{\rm NL}/(2\eL)$,
\begin{equation}
A_\perp|\mathcal L\mathcal N_0|^2=\frac{\omega^2d_{\rm NL}^2}{8\varepsilon_0c\,{\eL}^2}\,P.
\label{S-powernorm}
\end{equation}
Inserted in Eq. \eqref{rate} of the main text, Eq. \eqref{S-powernorm} expresses the rate in terms of the incident pump power, and the quantization area $A_\perp$ cancels.

% =====================================================================
\section{Derivation of entanglement measures}\label{suppTOC23}
\label{S-azimuthal}

This section gives the closed form of the aperture-integrated density matrix of Eq. \eqref{rhoR} of the main text, used for Fig. \ref{Fig5} and for the fidelity, purity and Wootters concurrence defined in Sec. \ref{kernel}. We decompose the laboratory kernel on the Bell basis and expand the Bell amplitudes in harmonics of the azimuth $\beta$, which reduces the azimuthal integral to a sum of orthogonal terms and gives the fidelity to $\ket{B_{\rm P}}$ in closed form for any pump polarization.

\subsection{Bell decomposition of the laboratory kernel}\label{suppTOC24}

Let $\check M=\mathcal F_{\xi_n}M\mathcal F_{\xi_{n'}}$, and let $\mathbf e_p=\hat{\bm\rho}$ and $\mathbf e_s=\hat{\mathbf s}$ be the columns of $\mathcal U(\beta)$, so that $M^{\rm lab}=-\sum_{\sigma\sigma'}\check M_{\sigma\sigma'}\mathbf e_\sigma\mathbf e_{\sigma'}^{\rm T}$. In terms of the identity and of the real matrices $\sigma_z$, $\sigma_x$ and $i\sigma_y$ ($\sigma_{x,y,z}$ the Pauli matrices), the four dyadic products are $\hat{\bm\rho}\hat{\bm\rho}^{\rm T}=\frac12(\openone+\cos2\beta\,\sigma_z+\sin2\beta\,\sigma_x)$, $\hat{\mathbf s}\hat{\mathbf s}^{\rm T}=\frac12(\openone-\cos2\beta\,\sigma_z-\sin2\beta\,\sigma_x)$, $\hat{\bm\rho}\hat{\mathbf s}^{\rm T}=\frac12(i\sigma_y-\sin2\beta\,\sigma_z+\cos2\beta\,\sigma_x)$ and $\hat{\mathbf s}\hat{\bm\rho}^{\rm T}=\frac12(-i\sigma_y-\sin2\beta\,\sigma_z+\cos2\beta\,\sigma_x)$, so that
\begin{equation}
\begin{aligned}
M^{\rm lab}=-\tfrac12\Bigl[&\mathcal P_+\openone+\mathcal Q_-i\sigma_y+(\mathcal P_-\cos2\beta-\mathcal Q_+\sin2\beta)\sigma_z+(\mathcal P_-\sin2\beta+\mathcal Q_+\cos2\beta)\sigma_x\Bigr],
\end{aligned}
\label{S-Mlabdyad}
\end{equation}
with $\mathcal P_\pm=\check M_{pp}\pm\check M_{ss}$ and $\mathcal Q_\pm=\check M_{ps}\pm\check M_{sp}$. The vectorization $M^{\rm lab}\to\mathbf m=\sum_{jl}M^{\rm lab}_{jl}\ket{jl}$ maps $\openone$, $i\sigma_y$, $\sigma_z$ and $\sigma_x$ onto $\sqrt2\ket{\Phi^+}$, $\sqrt2\ket{\Psi^-}$, $\sqrt2\ket{\Phi^-}$ and $\sqrt2\ket{\Psi^+}$. Inserting Eq. \eqref{M} of the main text,
\begin{equation}
\mathcal P_\pm=\alpha_\pm c_{\rm P}+ \alpha^{(z)} c_{\rm P}^{(z)},\qquad\mathcal Q_\pm=\mu_\pm s_{\rm P}+ \mu_\pm^{(z)} s_{\rm P}^{(z)},
\label{S-PQ}
\end{equation}
with
\begin{equation}
\begin{aligned}
\alpha_\pm&=\xi_n\xi_{n'}a_{pp}\pm a_{ss}, & \mu_\pm&=\xi_na_{ps}\pm\xi_{n'}a_{sp},\\
 \alpha^{(z)}&=\xi_n\xi_{n'}b_{pp}, &  \mu_\pm^{(z)}&=\xi_nb_{ps}\pm\xi_{n'}b_{sp}.
\end{aligned}
\label{S-alphamu}
\end{equation}

\subsection{Different $\beta$-orders and closed form of the density matrix}\label{suppTOC25}
\label{S-harmonics}

Let $D_0=\alpha_--\mu_+$, $\Sigma_4=\alpha_-+\mu_+$, $D_1= \alpha^{(z)}- \mu_+^{(z)}$ and $\Sigma_3= \alpha^{(z)}+ \mu_+^{(z)}$. With Eq. \eqref{S-pumpfun} and the trigonometric product-to-sum identities, the Bell amplitudes $A_{\rm B}=\sqrt2\langle{\rm B}|\mathbf m\rangle$ are
\begin{equation}
\begin{aligned}
A_{\Phi^+}={}&-\alpha_+c_{\rm P}- \alpha^{(z)} c_{\rm P}^{(z)},\qquad A_{\Psi^-}=-\mu_-s_{\rm P}- \mu_-^{(z)}s_{\rm P}^{(z)},\\
A_{\Phi^-}={}&-\tfrac12\bigl[aD_0+\Sigma_4(a\cos4\beta-b\sin4\beta)\\
&+D_1(a\cos\beta-b\sin\beta)+\Sigma_3(a\cos3\beta+b\sin3\beta)\bigr],\\
A_{\Psi^+}={}&-\tfrac12\bigl[-bD_0+\Sigma_4(a\sin4\beta+b\cos4\beta)\\
&+D_1(a\sin\beta+b\cos\beta)+\Sigma_3(a\sin3\beta-b\cos3\beta)\bigr].
\end{aligned}
\label{S-Bellharm}
\end{equation}
Writing $\mathbf m=\mathbf c_0+\sum_{\ell=1}^{4}(\mathbf c_\ell\cos\ell\beta+\mathbf s_\ell\sin\ell\beta)$, the coefficient vectors in the basis $\{\ket{\Phi^+},\ket{\Psi^-},\ket{\Phi^-},\ket{\Psi^+}\}$ are
\begin{equation}
\begin{aligned}
\mathbf c_0&=\tfrac{1}{2\sqrt2}(0,0,-aD_0,bD_0),\\
\mathbf c_1&=\tfrac{1}{\sqrt2}(-a \alpha^{(z)},b \mu_-^{(z)},-\tfrac12aD_1,-\tfrac12bD_1),\\
\mathbf s_1&=\tfrac{1}{\sqrt2}(-b \alpha^{(z)},-a \mu_-^{(z)},\tfrac12bD_1,-\tfrac12aD_1),\\
\mathbf c_2&=\tfrac{1}{\sqrt2}(-a\alpha_+,-b\mu_-,0,0),\quad
\mathbf s_2=\tfrac{1}{\sqrt2}(b\alpha_+,-a\mu_-,0,0),\\
\mathbf c_3&=\tfrac{1}{2\sqrt2}(0,0,-a\Sigma_3,b\Sigma_3),\quad\hspace{0.24cm}
\mathbf s_3=\tfrac{1}{2\sqrt2}(0,0,-b\Sigma_3,-a\Sigma_3),\\
\mathbf c_4&=\tfrac{1}{2\sqrt2}(0,0,-a\Sigma_4,-b\Sigma_4),\quad
\mathbf s_4=\tfrac{1}{2\sqrt2}(0,0,b\Sigma_4,-a\Sigma_4).
\end{aligned}
\label{S-harmvec}
\end{equation}
Since terms of different order are orthogonal over a full period,
\begin{equation}
\int_0^{2\pi}d\beta\,\mathbf m\mathbf m^\dagger=2\pi\mathbf c_0\mathbf c_0^\dagger+\pi\sum_{\ell=1}^{4}\bigl(\mathbf c_\ell\mathbf c_\ell^\dagger+\mathbf s_\ell\mathbf s_\ell^\dagger\bigr),
\label{S-rhoharm}
\end{equation}
and the radial integral with the weight of Eq. \eqref{rhoR} of the main text yields every element of the density matrix. 

\subsection{Derivation of the fidelity}\label{suppTOC26}
\label{S-fidelity}

For a single pair of directions, the fidelity is computed with the laboratory-frame state, $F(\kappa,\beta)=|\langle B_{\rm P}|\mathbf m\rangle|^2/\|\mathbf m\|^2$. For the aperture-integrated state, $F=\langle B_{\rm P}|\hat\varrho|B_{\rm P}\rangle/{\rm tr}\hat\varrho$. In the basis of Eq. \eqref{S-harmvec}, $\ket{B_{\rm P}}=(0,0,a,-b)$, the vectors $\mathbf c_2$, $\mathbf s_2$ do not contribute, and
\begin{equation}
\begin{aligned}
\langle B_{\rm P}|\mathbf c_0\rangle&=-\frac{D_0}{2\sqrt2},\\
\sum_{\mathbf v=\mathbf c_3,\mathbf s_3}|\langle B_{\rm P}|\mathbf v\rangle|^2&=\frac{|\Sigma_3|^2}{8}\bigl(1+S_3^2\bigr),\\
\sum_{\mathbf v=\mathbf c_\ell,\mathbf s_\ell}|\langle B_{\rm P}|\mathbf v\rangle|^2&=\frac{|X_\ell|^2}{8}\bigl(S_1^2+S_2^2\bigr),\quad(\ell,X_\ell)=(1,D_1),(4,\Sigma_4),
\end{aligned}
\end{equation}
where $S_1=|a|^2-|b|^2$, $S_2=2{\rm Re}(ab^*)$ and $S_3=2{\rm Im}(ab^*)\equiv p_c$ are the normalized Stokes parameters of the pump, with $S_1^2+S_2^2+S_3^2=1$. Hence $\int d\beta|\langle B_{\rm P}|\mathbf m\rangle|^2=\frac{\pi}{4}[|D_0|^2+\frac{1-p_c^2}{2}(|\Sigma_4|^2+|D_1|^2)+\frac{1+p_c^2}{2}|\Sigma_3|^2]$, and, dividing by the trace,
\begin{equation}
F=\frac{\displaystyle\int_0^{\rm NA}\!\frac{\kappa d\kappa}{1-\kappa^{2}}\Bigl[|D_0|^{2}+\tfrac{1-p_c^{2}}{2}\bigl(|\Sigma_4|^{2}+|D_1|^{2}\bigr)+\tfrac{1+p_c^{2}}{2}|\Sigma_3|^{2}\Bigr]}{\displaystyle4\int_0^{\rm NA}\!\frac{\kappa d\kappa}{1-\kappa^{2}}\Bigl(\sum|a_{\sigma\sigma'}|^{2}+\sum|b_{\sigma\sigma'}|^{2}\Bigr)}.
\label{S-Fint}
\end{equation}

\end{document}